\documentclass{article}
\usepackage{iclr2027_conference,times}
\usepackage{amsmath,amssymb,graphicx,booktabs,multirow}
\usepackage{hyperref}
\usepackage{xurl}
\title{Conferencing Tokens: Learning Compact Human Representations for Video Communication}
\author{%
  Jun Xu\textsuperscript{1}\enspace Sujing Li\textsuperscript{1}\enspace
  Zhengxue Cheng\textsuperscript{1}\enspace Ronghua Wu\textsuperscript{2}\enspace
  Qunshan Gu\textsuperscript{2}\enspace Li Song\textsuperscript{1}\\
  \normalfont\textsuperscript{1}Shanghai Jiao Tong University\qquad
  \textsuperscript{2}Ant Group}
\iclrfinalcopy
\hypersetup{pdftitle={Conferencing Tokens: Learning Compact Human Representations for Video Communication},
            pdfauthor={Jun Xu, Sujing Li, Zhengxue Cheng, Ronghua Wu, Qunshan Gu, Li Song}}

\begin{document}
\maketitle
\lhead{}

\begin{abstract}
Video conferencing serves both human participants and intelligent assistants, yet pixel-based communication requires models to decode video and process long visual input sequences. We introduce Conferencing Tokens, a compact, transmissible representation of people in motion that connects the same decoded output to different downstream models. Initialized from pretrained geometry, the tokenizer combines rate--distortion learning with causal temporal entropy modeling to form a shared framewise interface. The decoded representation supports video reconstruction with person-specific appearance models and enters a language model directly through a learned interface, using one input position per frame. Experiments show a mean BD-PSNR gain of $0.53$~dB over a facial-parameter-based conferencing coding baseline. Compared with conventional pixel-based video communication, Conferencing Tokens achieve higher meeting-state prediction accuracy at lower transmission rates, while substantially reducing language-model input tokens. These findings show that a compact representation learned for communication and reconstruction can also serve as an effective language-model interface.
The project page is available at \url{https://avery-xu.github.io/conferencing-tokens/}.

\end{abstract}

\begin{figure}[!htb]
    \centering
    \includegraphics[trim=20mm 32.5mm 45mm 37mm, clip, width=\linewidth]{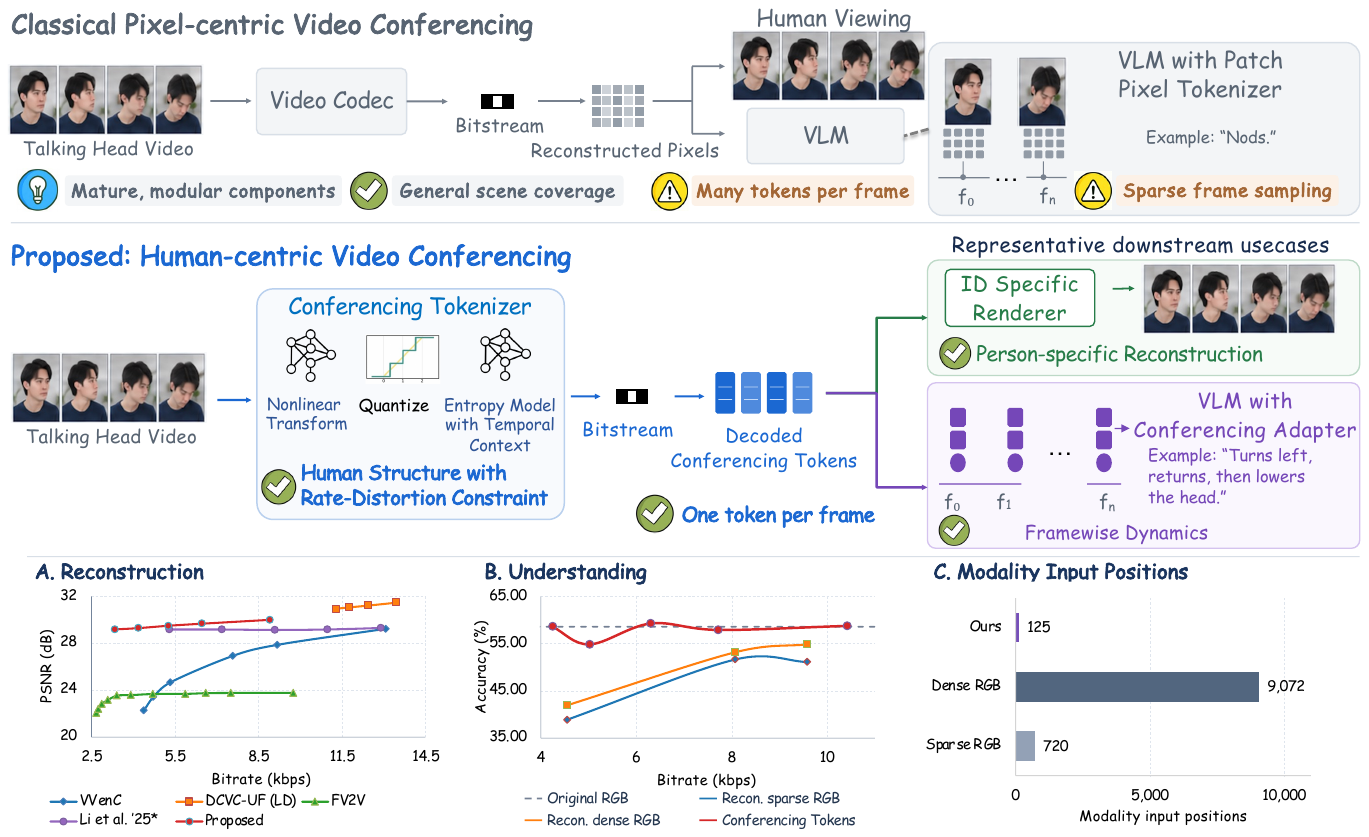}
    \caption{Conferencing Tokens connect a compressed human representation to person-specific video reconstruction and language-based behavior understanding. The pixel pipeline transmits frames and then tokenizes them for a VLM; our pipeline provides one Conferencing Token input position per frame to a learned language interface. Lower panels summarize reconstruction quality, accuracy on the understanding task, and modality input-position counts.}
    \label{fig:teaser}
\end{figure}

\section{Introduction}
Video conferencing is becoming a shared environment for human participants and intelligent assistants. Beyond speech, facial expressions, head movements, and head orientation convey nonverbal cues that help people follow interactions and provide context for automated meeting analysis. Recent meeting-understanding benchmarks examine the integration of verbal and nonverbal evidence~\citep{wang2026meetingtom}. The same evolving visual information therefore serves two consumers: remote participants viewing one another and meeting assistants analyzing their interactions.

Pixels provide a general, modular interface between communication and these consumers, with video codecs efficiently exploiting spatial and temporal redundancy. For language-based analysis, the received stream is decoded into frames and then visually encoded into model inputs. Dense inputs can incur substantial token costs, while sparse sampling under a fixed budget reduces temporal coverage. This general visual interface is not explicitly organized around the person and their behavior, motivating a direct, compact interface tailored to these consumers.

Prior work on human--machine and multipurpose compression connects reconstruction with machine analysis~\citep{choi2022image,choi2022video}, while learned visual interfaces connect visual representations to language models~\citep{li2023blip2}. These precedents raise a specific question for conferencing: can we learn a compact, transmissible representation of changing human behavior whose decoded form both preserves reconstructability and directly supports downstream models? Addressing this question calls for jointly evaluating transmission bitrate, reconstruction quality, understanding performance, and language-model input length.

We introduce \emph{Conferencing Tokens}, a shared dynamic representation extracted from person video, transmitted as a bitstream, and reconstructed at the receiver (Figure~\ref{fig:teaser}). Geometric initialization, geometric constraints, and causal temporal entropy models guide the learning of a compressible representation of facial motion, head pose, and root motion. The same decoded representation drives person-video reconstruction with a prebuilt person-specific appearance model and directly enters a language model through a learned interface. Downstream adaptation keeps the tokenizer fixed.

We evaluate person-video reconstruction and transcript-assisted meeting-state prediction. Reconstruction achieves a mean BD-PSNR gain of $+0.53$~dB over a facial-parameter-based conferencing codec baseline~\citep{li2026lightweight}. For meeting-state prediction, direct access to the shared representation improves accuracy over analysis of transmitted pixel video. This gain comes with lower transmission bitrate and substantially fewer language-model input tokens. Measurements of processing speed and reusable appearance assets further characterize its practicality for conferencing.

Our contributions are summarized as follows:
\begin{enumerate}
    \item \textbf{A shared representation for communication and downstream models.} Conferencing Tokens connect transmission with person-video reconstruction and language analysis through the same decoded representation.
    \item \textbf{Representation learning for efficient transmission.} Geometric priors, learned latent and physical parameter branches, and causal temporal entropy models preserve human structure and motion under a rate constraint.
    \item \textbf{Evidence across reconstruction and understanding.} Experiments demonstrate favorable reconstruction rate--distortion performance and show that language adaptation retains meeting-state prediction accuracy with compact model inputs.
\end{enumerate}

\section{Related Work}

\paragraph{Human Representations for Transmission.}
Generative face video coding separates changing facial motion from appearance, using compact keypoints in Face-vid2vid~\citep{wang2021oneshot} or learned facial features in CFTE~\citep{chen2022cfte} to drive reconstruction. Geometry-based avatars provide an explicit reconstruction interface: FlashAvatar deforms Gaussians attached to a parametric face model~\citep{xiang2024flashavatar}, while the conferencing codec of \citet{li2026lightweight} transmits facial parameters to drive a Gaussian head model. Human--machine coding also connects reconstruction and analysis through scalable streams or human-centric representations~\citep{choi2022video,jiang2023adaptive}. Following the separation of motion and appearance, we learn a decoded human interface under a rate constraint and investigate its use beyond pixel reconstruction.

\paragraph{Structured Human Representations for Language Models.}
Structured human representations offer a language-model interface for motion and facial information. MotionGPT models tokenized body motion and text in a unified language framework~\citep{jiang2023motiongpt}. UniTalker uses a neural landmark codec to incorporate facial expression sequences into multimodal dialogue and audiovisual response generation~\citep{hu2025unitalker}; TDMM-LM connects 3D facial parameters with language for motion description and text-conditioned facial animation~\citep{song2026tdmmlm}. We study human representations learned under transmission-rate constraints, adapting the decoded outputs of a fixed tokenizer to reconstruction and language interfaces.

\paragraph{Compact Multimodal Language Interfaces.}
Compact multimodal interfaces address visual sequence length and the connection between representation spaces. LLaVA-Mini combines modality pre-fusion with visual compression before the language model~\citep{zhang2025llavamini}; FastVID reduces visual sequences through temporal segmentation and token pruning~\citep{shen2025fastvid}, and VoCo-LLaMA learns compression tokens through the language model~\citep{ye2025voco}. BLIP-2 connects frozen pretrained visual and language models through a learned interface~\citep{li2023blip2}. \citet{kao2025bridging} adapt compressed image latents to intermediate visual-encoder features for multimodal language models. Our interface directly consumes temporally coded person dynamics from the communication stream. We therefore evaluate communication bitrate and language-model input length separately, reflecting transmission and model-consumption costs.

\section{Method}

\subsection{System Overview and Problem Formulation}
\label{sec:system_overview}
The communication representation must support quantization and entropy coding, preserve human geometry and motion under a rate constraint, and provide a shared set of decoded values that directly connects to downstream models.

For a person-video sequence $x_{1:T}$ of duration $\tau$, we encode facial motion, head pose, and root motion into a bitstream $b$. Decoding reconstructs a sequence of Conferencing Tokens $H=\{h_t\}_{t=1}^{T}$:
\begin{equation}
 b=\mathcal{C}\bigl(Q(\mathcal{E}(x_{1:T}))\bigr),
 \qquad H=\mathcal{D}_{\mathrm{rec}}(b),
 \qquad h_t=(\hat e_t,\hat p_t),
 \label{eq:shared_stream}
\end{equation}
where $\mathcal{E}$ is the human encoder, $Q$ quantization, $\mathcal{C}$ entropy coding including the required hyperprior symbols, and $\mathcal{D}_{\mathrm{rec}}$ entropy decoding and reconstruction of the numerical values. Each frame token combines a learned latent representation $\hat e_t$ and explicit physical controls $\hat p_t$; both downstream interfaces consume this same decoded pair. The dynamic transmission bitrate is $R=|b|/\tau$, where $|b|$ is the coded stream length in bits and $\tau$ is the sequence duration in seconds.

\begin{figure}[!htb]
\centering
\includegraphics[trim=18mm 51mm 20mm 47mm, clip, width=\linewidth]{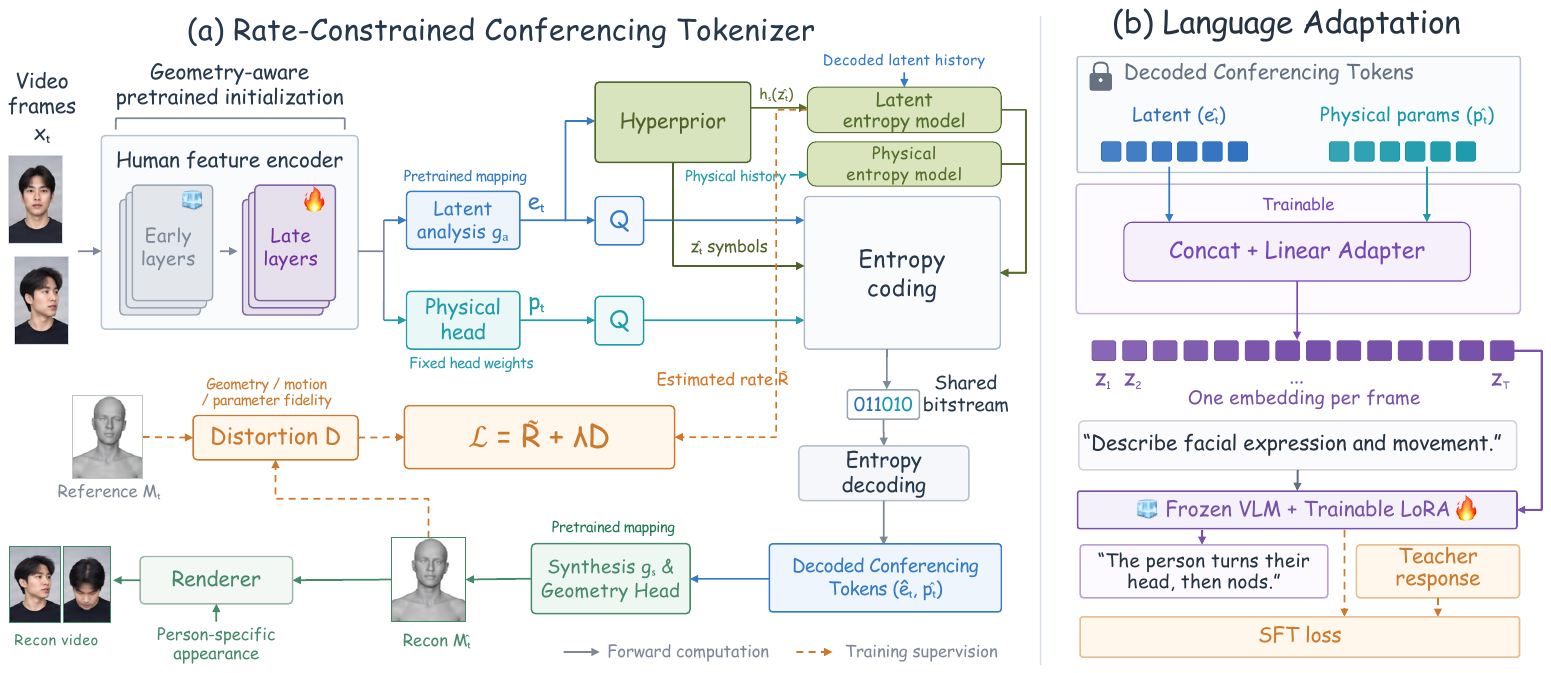}
\caption{Two-stage learning. (a) The decoded tokens are shared by geometry reconstruction and language adaptation. The geometry decoder recovers person geometry for rendering, while the language adapter consumes the tokens directly. Person-specific appearance is outside the dynamic stream. Dashed arrows indicate supervision. (b) With tokenizer/base-model weights fixed, SFT trains one linear adapter and LoRA; the teacher is absent at inference.}
\label{fig:method}
\end{figure}

We instantiate two representative interfaces. A geometry decoder and head $\mathcal{G}$ map $H$ to geometry rendered with prebuilt person-specific appearance assets $A$. A language adapter $\mathcal{P}$ maps $H$ to input embeddings $Z$ for a pretrained language model $\mathcal{L}$:
\begin{equation}
 \hat x_{1:T}=\mathcal{R}_{A}\bigl(\mathcal{G}(H)\bigr),
 \qquad Z=\mathcal{P}(H),
 \qquad \hat y=\mathcal{L}(Z,q,c),
 \label{eq:dual_use}
\end{equation}
Here, $q$ specifies the task and $c$ optional textual context. The language interface maps decoded token values directly to model input positions.

Training first learns the tokenizer through rate-constrained geometric reconstruction, then fixes it during downstream adaptation (Figure~\ref{fig:method}). Language adaptation changes how the model reads the representation while preserving the transmitted format and decoded values used for reconstruction.

\subsection{Rate-Constrained Temporal Tokenizer}
\label{sec:temporal_tokenizer}
\paragraph{Geometry-aware initialization.}
We start from the pretrained image-to-geometry mapping of SHeaP~\citep{schoneveld2025sheap} and introduce an intermediate representation subject to quantization and rate constraints. A full-rank SVD factorizes the original local prediction heads into analysis and synthesis transforms, preserving their mapping before quantization. New residual branches have zero-output initialization. We fix the earlier visual layers and original physical-head weights while optimizing later visual layers, analysis/synthesis transforms, and entropy models, allowing the features and intermediate representation to adapt under geometric supervision. Appendix~\ref{app:setup_impl} specifies the initialization and training configuration.

\paragraph{Latent representation and physical parameters.}
The latent branch encodes local deformation through a learned intermediate representation; synthesis recovers expression, eye-rotation, and eyelid controls. The physical branch retains explicit coordinates for pose and placement, with separate quantization. For frame features $f_t$, analysis produces $e_t=g_a(f_t)\in\mathbb{R}^{d_e}$ with $d_e=108$, while the physical head produces $p_t\in\mathbb{R}^{d_p}$ with $d_p=12$, comprising root rotation, translation, neck rotation, and jaw rotation. The branches are separately quantized and entropy modeled under joint geometric reconstruction supervision. Their decoded values form $h_t=(\hat e_t,\hat p_t)$: reconstruction applies synthesis to $\hat e_t$, whereas the language interface consumes the concatenated pair before synthesis. Parameter groups and quantization rules are given in Appendix~\ref{app:setup_impl}.

\paragraph{Temporal entropy models.}
Visual encoding remains framewise; causal Transformer entropy models use decoded history to predict current symbol probabilities, exploiting temporal correlations while retaining the framewise interface. Following hyperprior coding~\citep{balle2018hyperprior}, the latent branch derives $z_t=h_a(e_t)\in\mathbb{R}^{d_z}$ and quantizes it. Hyperlatent symbols are decoded first; their synthesized information $h_s(\hat z_t)$ combines with reconstructed latent history $\hat e_{<t}$ to predict the latent-symbol mean and scale. The physical model conditions only on reconstructed physical history $\hat p_{<t}$, without a separate hyperprior. Both models use receiver-reconstructable history, providing consistent conditions for encoding and decoding. The estimated code length in bits per frame is
\begin{equation}
\begin{split}
\widetilde R=\frac{1}{T}\sum_t\bigl[&-\log_2 P_z(\hat z_t)
-\log_2 P_e(\hat e_t\mid h_s(\hat z_t),\hat e_{<t})\\
&-\log_2 P_p(\hat p_t\mid\hat p_{<t})\bigr].
\end{split}
\label{eq:latent_rate}
\end{equation}
Here, each $P$ is the discrete probability mass of a quantized symbol under its logistic model, and hatted variables denote reconstructed values. Hyperlatents recover coding conditions without adding language-model input positions. Appendix~\ref{app:setup_impl} details history windows, resets, and decoding.

\paragraph{Rate--distortion training and measured rate.}
We jointly optimize the representation and entropy models, balancing estimated transmission cost with geometric and motion fidelity. With forward-pass rounding and straight-through gradients, the objective is
\begin{equation}
\mathcal{L}_{\mathrm{tok}}=\widetilde R+\lambda D,
\qquad \lambda>0,
\label{eq:tokenizer_rd}
\end{equation}
where $D$ compares decoded geometry and controls with references from the pretrained geometric model. Local geometric distortion constrains deformation; world-space distortion constrains geometry after pose and translation. Local velocity matches changes in deformation between adjacent frames, while non-expression parameter fidelity directly constrains rotations, translation, and other explicit controls alongside vertex supervision. Tokenizer learning uses these geometry and motion objectives; person-specific appearance reconstruction is handled by downstream renderer adaptation. Loss weights and normalization are specified in Appendix~\ref{app:setup_impl}.

Evaluation measures actual dynamic payload bitrate by entropy coding the symbols of both branches and the latent-branch hyperlatents, with the counting convention in Appendix~\ref{app:payload_accounting}.

\subsection{Reconstruction for Human Viewing}
\label{sec:human_viewing}
For reconstruction in Equation~\ref{eq:dual_use}, synthesis maps $\hat e_t$ to local FLAME coordinates~\citep{li2017flame}, combined with physical parameters $\hat p_t$ and static shape $s$. FlashAvatar~\citep{xiang2024flashavatar} deforms person-specific Gaussians using this geometry. Prebuilt shape and appearance supply static identity information and visual detail outside the dynamic stream. Root motion has no independent shoulder/arm/torso joints; ``upper body'' denotes the evaluation region.

\subsection{Language Adaptation Interface}
\label{sec:language_adaptation}
\paragraph{Continuous input interface.}
Entropy decoding reconstructs numerical vectors $(\hat e_t,\hat p_t)$ from transmitted symbols. An affine adapter $\mathcal{P}_{\phi}:\mathbb{R}^{d_e+d_p}\to\mathbb{R}^{d_{\mathrm{LM}}}$ maps their concatenation into the language model's continuous embedding space of dimension $d_{\mathrm{LM}}$. The resulting embeddings serve as soft inputs rather than language-vocabulary token identifiers. This connects the communication representation to the model without text serialization or additional vocabulary-based quantization.

\paragraph{Framewise organization.}
Each frame occupies one input position, retaining framewise motion information without temporal pooling or subsampling. A learned embedding preserves the position of a missing or invalid frame:
\begin{equation}
 \zeta_t=
 \begin{cases}
 W_{\phi}[\hat e_t;\hat p_t]+b_{\phi}, & \text{if frame }t\text{ is valid},\\
 \zeta_{\mathrm{miss}}, & \text{otherwise}.
 \end{cases}
 \label{eq:framewise_adapter}
\end{equation}
The trainable parameters are $W_{\phi}$, $b_{\phi}$, and $\zeta_{\mathrm{miss}}$. The sequence $Z=\{\zeta_t\}_{t=1}^{T}$ accompanies $q$ and $c$; the language model handles interactions across frames. Input organization and dimensions appear in Appendices~\ref{app:setup_eval} and~\ref{app:language_impl}.

\paragraph{Answer-supervised adaptation.}
Attention LoRA~\citep{hu2022lora} adapts how the model reads the projected inputs and generates answers. We jointly optimize it with the adapter, freezing the tokenizer and base model. Given fixed responses $y^*$, answer-only SFT minimizes
\begin{equation}
 \mathcal{L}_{\mathrm{SFT}}
 =-\frac{1}{|\mathcal{A}|}\sum_{i\in\mathcal{A}}
 \log p_{\phi,\Delta}(y_i^*\mid \mathcal{P}_{\phi}(H),q,c,y_{<i}^*),
 \label{eq:answer_sft}
\end{equation}
where $\mathcal{A}$ indexes answer positions including the end-of-sequence token, $\phi$ denotes the adapter parameters, and $\Delta$ the attention LoRA parameters. Prompt and human-input positions are excluded from the loss. The targets are dense-RGB teacher responses, with a subset refined through AI-assisted annotation (Appendix~\ref{app:setup_data}). Exploratory response-distillation and hidden-supervision objectives are reported separately in Appendix~\ref{app:adaptation_objectives}.

\section{Experiments}
\subsection{Experimental Setup}
\label{sec:experimental_setup}
\paragraph{Training data and configuration.}
Tokenizer data comprise 10,925 accepted clips from AMI~\citep{carletta2006ami}, CCDb+~\citep{deng2025ccdb}, NeRSemble~\citep{kirschstein2023nersemble}, Open3DFaceVid~\citep{song2026tdmmlm}, and VFHQ~\citep{xie2022vfhq}. This pool supplies 12,015 training and 1,411 validation question--answer pairs. Five target rates (3/4.5/6/7.5/9~kbps) use separate downstream models; we report measured payload rates. Appendix~\ref{app:experimental_setup} details data and training.

\paragraph{Reconstruction evaluation.}
Eight NeRFBlendShape~\citep{gao2022nerfblendshape} identities use $512\times512$ frames: the final 500 per identity are tested; the remainder train renderers per identity/rate. Training-subset PSNR selects one checkpoint for all metrics (Appendix~\ref{app:checkpoint_selection}). Baselines are VVenC~\citep{wieckowski2021vvenc}/VVC~\citep{bross2021vvc}, low-delay DCVC-UF~\citep{li2026ultra}, FV2V~\citep{wang2021oneshot}, and Li et al.\ '25$^*$~\citep{li2026lightweight}, adapted to SHeaP inputs. YUV420 PSNR, RGB SSIM~\citep{wang2004ssim}, and LPIPS~\citep{zhang2018lpips} use shared foreground masks.

\begin{table}[htb]
\begingroup
\centering\small
\setlength{\tabcolsep}{1pt}
\caption{STATE prediction and input cost across input representations and adaptation settings. Local evaluations use Qwen3-VL-8B with shared transcripts. SFT models use the same QA supervision and training budget; the adapted RGB checkpoint is shared across original and VVenC-decoded inputs. Paired comparisons use the common 589-example subset.}
\label{tab:understanding_performance}
\begin{tabular*}{\linewidth}{@{\extracolsep{\fill}}llcrrrrr@{}}
\toprule
 & Model & SFT & $N$ & Rate (kbps)$\downarrow$ & Acc. (\%)$\uparrow$ & Macro-F1 (\%)$\uparrow$ & Tokens$\downarrow$ \\
\midrule
\multirow{8}{*}{\rotatebox{90}{Published}} & Chance$^{\dagger}$ & --- & 600 & --- & 14.29 & 14.29 & --- \\
 & Human$^{\dagger}$ & --- & 600 & --- & 86.33 & 75.79 & --- \\
 & Gemini-3 Pro$^{\dagger}$ & --- & 600 & --- & \textbf{59.00} & \textbf{30.39} & --- \\
 & GPT-4o$^{\dagger}$ & --- & 600 & --- & 36.06 & 14.23 & --- \\
 & GPT-5$^{\dagger}$ & --- & 600 & --- & \underline{55.67} & \underline{28.69} & --- \\
 & Qwen2.5-VL-32B$^{\dagger}$ & --- & 600 & --- & 55.50 & 26.57 & --- \\
 & Qwen3-VL-8B$^{\dagger}$ & --- & 600 & --- & 42.17 & 23.74 & --- \\
 & Qwen3-VL-32B$^{\dagger}$ & --- & 600 & --- & 38.00 & 19.89 & --- \\
\midrule
\multirow{8}{*}{\rotatebox{90}{Original RGB}} & Qwen3-VL-8B (Sparse) & $\times$ & 600 & --- & 59.00 & 26.32 & 720 \\
 & Qwen3-VL-8B (Dense) & $\times$ & 600 & --- & 59.00 & 22.51 & 9,072 \\
 & Qwen3-VL-8B (Sparse) & $\times$ & 589 & --- & \underline{58.40} & \underline{26.19} & 720 \\
 & Qwen3-VL-8B (Sparse) & $\checkmark$ & 589 & --- & \textbf{58.57} & 23.45 & 720 \\
 & Qwen3-VL-8B (Dense) & $\times$ & 589 & --- & \underline{58.40} & 22.38 & 9,072 \\
 & Qwen3-VL-8B (FastVID) & $\times$ & 589 & --- & 58.06 & \textbf{27.30} & \textbf{125} \\
 & Qwen3-VL-8B (FastVID) & $\checkmark$ & 589 & --- & 57.39 & 25.08 & \textbf{125} \\
 & Qwen3-VL-8B (Low-res.) & $\checkmark$ & 589 & --- & 53.82 & 22.05 & \textbf{125} \\
\midrule
\multirow{2}{*}{\rotatebox{90}{\shortstack{Text\\only}}} & Qwen3-VL-8B & $\times$ & 589 & --- & 47.54 & 22.51 & 0 \\
 & Qwen3-VL-8B & $\checkmark$ & 589 & --- & 41.60 & 14.14 & 0 \\
\midrule
\multirow{16}{*}{\rotatebox{90}{VVenC-decoded RGB}} & Qwen3-VL-8B (QP63, Sparse) & $\times$ & 589 & 4.55 & 38.88 & 17.85 & 720 \\
 & Qwen3-VL-8B (QP63, Sparse) & $\checkmark$ & 589 & 4.55 & 42.11 & 20.21 & 720 \\
 & Qwen3-VL-8B (QP63, Dense) & $\times$ & 589 & 4.55 & 41.94 & 20.51 & 9,072 \\
 & Qwen3-VL-8B (QP63, FastVID) & $\checkmark$ & 589 & 4.55 & 35.65 & 17.43 & \textbf{125} \\
 & Qwen3-VL-8B (QP63, Low-res.) & $\checkmark$ & 589 & 4.55 & 46.35 & 21.17 & \textbf{125} \\
 & Qwen3-VL-8B (QP52, Sparse) & $\times$ & 589 & 8.06 & 51.61 & 22.89 & 720 \\
 & Qwen3-VL-8B (QP52, Sparse) & $\checkmark$ & 589 & 8.06 & 53.14 & 22.04 & 720 \\
 & Qwen3-VL-8B (QP52, Dense) & $\times$ & 589 & 8.06 & 53.14 & 22.55 & 9,072 \\
 & Qwen3-VL-8B (QP52, FastVID) & $\times$ & 589 & 8.06 & 50.42 & 22.27 & \textbf{125} \\
 & Qwen3-VL-8B (QP52, FastVID) & $\checkmark$ & 589 & 8.06 & 53.99 & 23.28 & \textbf{125} \\
 & Qwen3-VL-8B (QP52, Low-res.) & $\checkmark$ & 589 & 8.06 & 54.84 & 22.03 & \textbf{125} \\
 & Qwen3-VL-8B (QP50, Sparse) & $\times$ & 589 & 9.58 & 51.10 & 21.87 & 720 \\
 & Qwen3-VL-8B (QP50, Sparse) & $\checkmark$ & 589 & 9.58 & \textbf{55.69} & \underline{23.72} & 720 \\
 & Qwen3-VL-8B (QP50, Dense) & $\times$ & 589 & 9.58 & 54.84 & 23.23 & 9,072 \\
 & Qwen3-VL-8B (QP50, FastVID) & $\checkmark$ & 589 & 9.58 & \underline{55.52} & 23.60 & \textbf{125} \\
 & Qwen3-VL-8B (QP50, Low-res.) & $\checkmark$ & 589 & 9.58 & 55.35 & \textbf{23.81} & \textbf{125} \\
\midrule
\multirow{5}{*}{\rotatebox{90}{\shortstack{Conferencing\\Tokens}}} & Proposed ($\lambda=12.5$) & $\checkmark$ & 589 & 4.24 & 58.57 & \underline{22.35} & \textbf{125} \\
 & Proposed ($\lambda=814$) & $\checkmark$ & 589 & 5.02 & 54.84 & 20.52 & \textbf{125} \\
 & Proposed ($\lambda=7687$) & $\checkmark$ & 589 & 6.30 & \textbf{59.25} & 21.91 & \textbf{125} \\
 & Proposed ($\lambda=24651$) & $\checkmark$ & 589 & 7.71 & 57.89 & 21.00 & \textbf{125} \\
 & Proposed ($\lambda=70000$) & $\checkmark$ & 589 & 10.41 & \underline{58.74} & \textbf{23.13} & \textbf{125} \\
\bottomrule
\end{tabular*}
\par\smallskip
\begin{minipage}{\linewidth}
\footnotesize
$\dagger$ Published MeetingToM results~\citep{wang2026meetingtom}; the 600-example rows provide context. SFT $\checkmark/\times$: with/without additional adaptation. Sparse/Dense sample at 2/25~fps. FastVID denotes our Qwen3-VL adaptation; FastVID and Low-res. use the same sparse frames, with token merging and $160\times160$ resizing, respectively (Appendix~\ref{app:matched_controls}). Bold/underline mark best/second-best accuracy and macro-F1 separately among published models, local $N=589$ Original RGB rows, VVenC-decoded RGB rows, and Proposed rows; ties share a mark. Tokens count modality input positions, not coded symbols or total context length. $\lambda$ is the tokenizer rate--distortion training parameter.
\end{minipage}
\endgroup
\end{table}

\paragraph{Understanding evaluation.}
STATE~\citep{wang2026meetingtom} predicts seven meeting states from five-second clips and shared transcripts. Original RGB, VVenC-decoded RGB, and Conferencing Tokens (CT) use 589 paired examples. Alongside unadapted RGB, we evaluate sparse-RGB and transcript-only SFT controls with the same QA targets, split, and training budget as Proposed. Original and VVenC-decoded video share the adapted RGB weights. We adapt FastVID~\citep{shen2025fastvid} to Qwen3-VL-8B and include reduced-resolution inputs as compact RGB baselines (Appendix~\ref{app:matched_controls}). We report accuracy, macro-F1, and modality positions. Appendix~\ref{app:setup_eval} details protocols, including CREMA-D~\citep{cao2014cremad} and FEC-Bench~\citep{zhao2026fecbench}.

\begin{figure}[!htb]
\centering
\includegraphics[trim=5mm 5mm 2mm 6mm, clip, width=\linewidth]{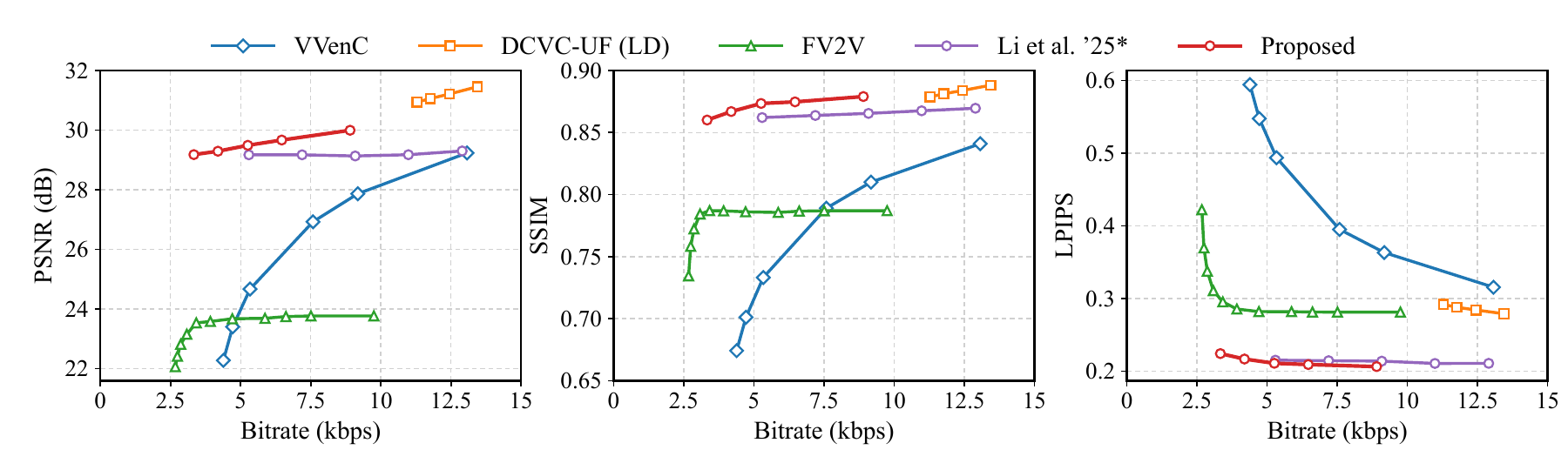}
\caption{Reconstruction rate--distortion over eight identities, equally averaged. Foreground PSNR, SSIM, and LPIPS use common evaluation regions and measured dynamic bitrate. Li et al.\ '25$^*$ denotes our adapted implementation. Appendix~\ref{app:reconstruction} specifies evaluation and static-asset accounting.}
\label{fig:reconstruction_rd}
\end{figure}

\subsection{Evaluation on Representative Downstream Tasks}
\label{sec:shared_token_evaluation}

\paragraph{Reconstruction rate--distortion.}
Figure~\ref{fig:reconstruction_rd} shows competitive foreground reconstruction in the evaluated low-rate range. Relative to parameter-based conferencing coding, Conferencing Tokens achieve comparable or better quality at lower rates: PSNR and SSIM improve over much of the overlapping range, while LPIPS is close or modestly lower. The mean BD-PSNR gain over Li et al.\ '25$^*$ is $+0.53$~dB across eight identities (Appendix~\ref{app:bd_psnr}). This comparison uses person-specific geometric priors and prebuilt appearance assets. The general video codecs cover different rate ranges; DCVC-UF (LD) achieves higher PSNR above $11$~kbps.

\paragraph{Understanding quality and input cost.}
\begingroup
Conferencing Tokens achieve 59.25\% STATE accuracy at 6.30~kbps, comparable to 58.57\% for original sparse RGB under matched SFT (Table~\ref{tab:understanding_performance}). Each five-second clip uses 125 modality positions, $5.76\times$/$72.6\times$ fewer than sparse/dense RGB. Latency gains over compact RGB are more modest (Table~\ref{tab:language_runtime}); timing uses the separately evaluated compact template (Appendix~\ref{app:language_runtime}).

In the communication setting, Conferencing Tokens achieve higher STATE accuracy at lower transmission rates. At 6.30~kbps, they obtain 59.25\% accuracy, compared with 53.14--54.84\% for VVenC-reconstructed RGB at 8.06~kbps across sparse sampling, FastVID, and reduced-resolution inputs under matched SFT. Both compact RGB controls use 125 modality input positions, matching the Conferencing Token interface. The accuracy advantage thus persists when comparing against pixel-based alternatives with the same modality input count. The paired gain over VVenC sparse RGB is 6.11 percentage points (meeting-group bootstrap 95\% CI: $[3.28,9.56]$; Appendix~\ref{app:paired_statistics}). Decoded facial parameters from Li et al.\ '25$^*$ also achieve similar STATE performance under matched adaptation; CT additionally delivers the reconstruction RD gains above (Appendix~\ref{app:coded_parameter_language}).

\paragraph{Contribution of person information.}
Conferencing Tokens provide task-relevant person information beyond the shared transcript. Under matched SFT, they improve accuracy and macro-F1 over the transcript-only model by 17.66 and 7.77 percentage points, respectively. With the CT model fixed, replacing its person-token sequence with one from another meeting lowers accuracy from 59.25\% to 40.75\%, showing the value of matched person dynamics (Appendix~\ref{app:input_dependence}).

\endgroup

\begin{figure}[t]
\centering
\includegraphics[trim=5mm 3mm 4mm 4mm, clip, width=\linewidth]{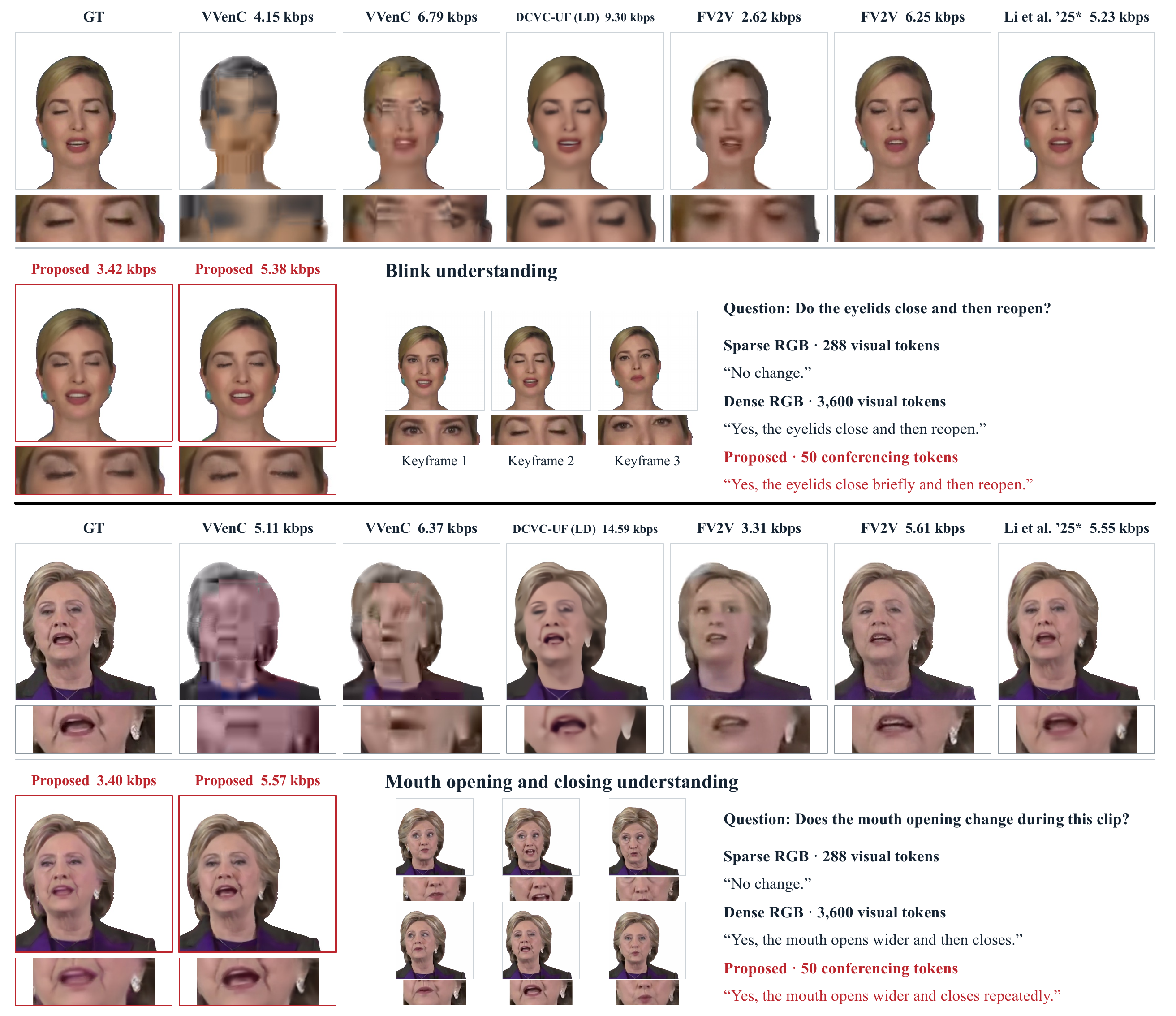}
\caption{Reconstruction and understanding of a blink (top) and mouth opening/closing (bottom). Reconstructions show the same instant and local crops under a common foreground mask on white; rates are measured over each person's full 500-frame sequence and are not strictly matched. Understanding uses two-second clips: sparse/dense RGB take 4/50 VVenC-reconstructed frames, while Proposed uses 50 input positions. Keyframes illustrate the actions; see Appendix~\ref{app:joint_qualitative} for inputs.}
\label{fig:qualitative_reconstruction}
\end{figure}

\paragraph{Qualitative reconstruction and understanding.}
Figure~\ref{fig:qualitative_reconstruction} shows that Conferencing Tokens retain recognizable eyelid closure and mouth deformation at low dynamic bitrates. The enlarged crops reveal differences in eyelid boundaries and mouth contours across reconstructions. For the corresponding two-second clips, the language model directly consumes 50 Conferencing Token input positions to describe blinking and mouth opening/closing. Dense RGB also identifies these actions, while sparse RGB answers \emph{No change} in both examples. These examples illustrate how the same decoded representation preserves visible facial changes for viewing and supports action descriptions through a compact language interface.

\begin{figure}[ht]
\centering
\includegraphics[trim=1mm 3mm 0mm 1mm, clip, width=\linewidth]{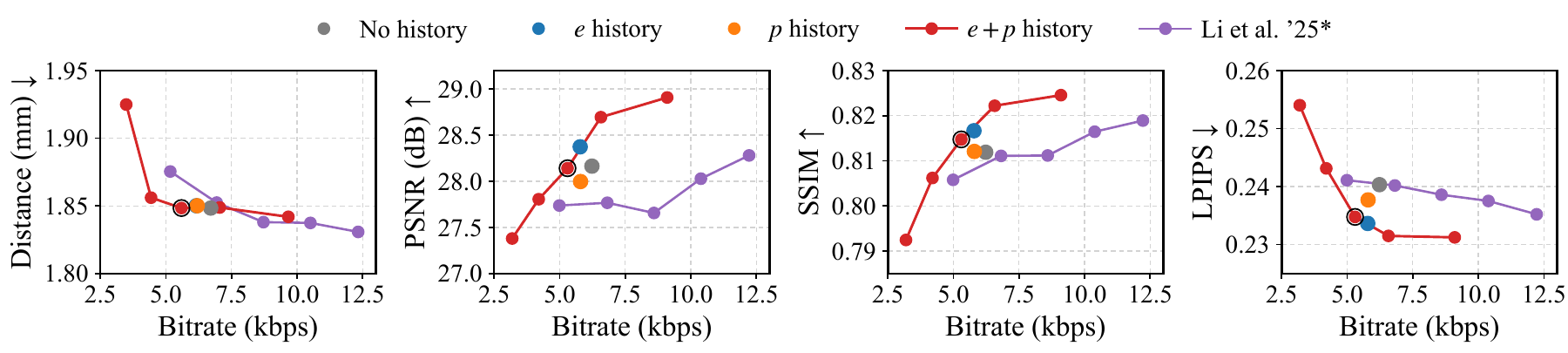}
\caption{Temporal entropy context. Geometry averages ten identities; reconstruction metrics and rates equally average ID~1/ID~2. The three isolated configuration points and the black-ringed red E+P point form the $\lambda=7687$ ablation. The full red E+P and purple Li et al.\ '25$^*$ D10--D50 curves provide rate--distortion context. Rates are measured; protocols appear in Appendix~\ref{app:temporal_evaluation}.}
\label{fig:temporal_modeling}
\end{figure}

\subsection{Effect of Temporal Entropy Context}
\label{sec:temporal_modeling_evaluation}
We test whether decoded history improves coding efficiency while preserving the framewise interface. At $\lambda=7687$, No history, E history, P history, and E+P history retain the same network capacity and current-frame hyperprior; masking controls which histories are used. The black ring in Figure~\ref{fig:temporal_modeling} identifies the E+P ablation point within the full RD curves.

On the independent ten-person geometry set, average distance stays near 1.85~mm while E+P reduces bitrate from 6.71 to 5.59~kbps (16.6\%). On the separate two-person reconstruction set, bitrate decreases from 6.23 to 5.30~kbps (14.9\%), with nearly unchanged PSNR and modest improvements in SSIM and LPIPS. E-only yields the best reconstruction metrics among the four configurations, whereas E+P further reduces rate. Thus, causal history improves codability with broadly stable geometric and reconstruction quality in the evaluated settings (Appendix~\ref{app:temporal_evaluation}).

\subsection{Controlled Geometric Sensitivity of Language Predictions}
\label{sec:geometric_grounding}
\begin{figure}[t]
\centering
\includegraphics[trim=10mm 5mm 10mm 7mm, clip, width=\linewidth]{ 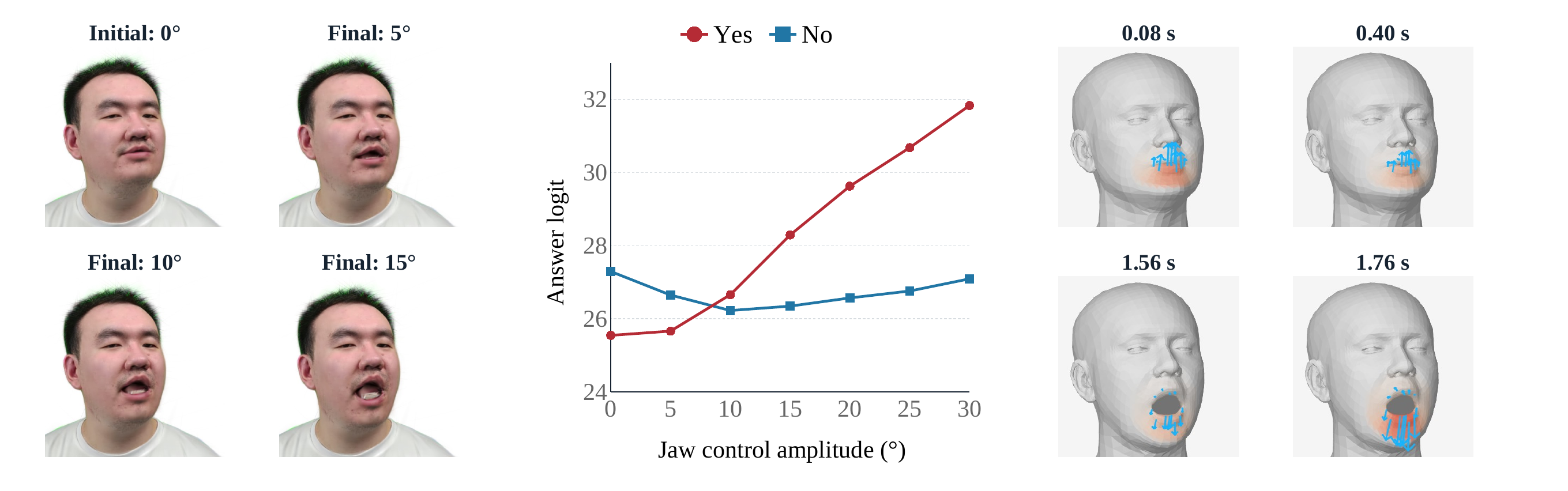}
\caption{Controlled mouth-opening analysis. Left: rendered examples at selected amplitudes. Middle: Yes/No answer logits over the full $0^\circ$--$30^\circ$ sweep. Right: geometric sensitivity at selected times in the $15^\circ$ sequence, favoring closing early and opening late. Colors show displacement magnitude; arrows indicate local directions that increase the Yes--No logit difference.}
\label{fig:geometric_grounding}
\end{figure}

We use controlled jaw motion to examine how language answers respond to geometric changes and interpret that response through the shared geometry decoder. For the 6~kbps-target SFT model, we vary jaw-opening amplitude while fixing the latent representation and other physical controls. Each two-second sequence receives the same question about whether the mouth becomes more open. Figure~\ref{fig:geometric_grounding} shows a growing Yes--No logit gap as jaw-opening amplitude increases.

Let $s(H;q)=\ell_{\mathrm{Yes}}-\ell_{\mathrm{No}}$. We map score-increasing latent and jaw input directions through the geometry decoder to vertex displacements:
\begin{equation}
 d_M=J_{\mathcal{G}}(H)\,P_{e,\mathrm{jaw}}\nabla_H s(H;q).
\label{eq:geometric_sensitivity}
\end{equation}
Here, $J_{\mathcal{G}}(H)$ is the geometry decoder's Jacobian and $P_{e,\mathrm{jaw}}$ selects the latent and jaw coordinates.
In the $15^\circ$ example, sensitivity concentrates around the mouth and jaw, favoring closing at selected early positions and opening at later positions. These directions accentuate the beginning-to-end opening contrast queried by the question. Arrows represent local answer-score sensitivity rather than the person's motion trajectory. The shared representation thus makes language predictions inspectable through geometric regions and temporal positions, providing an interface for analyzing how the model uses person dynamics (Appendix~\ref{app:geometric_grounding}).

\subsection{Practical Communication and Receiver Costs}
\label{sec:practical_costs}
\begingroup
\nopagebreak[4]
Conferencing also requires timely processing and efficient delivery. Beyond quality and accuracy, we therefore measure endpoint throughput, language-response latency, reusable appearance-asset size, and recovery after packet loss.

Over separate 500-frame passes at batch size one, online encoding sustains 38.41~fps; entropy decoding and RGB rendering with full-precision appearance assets sustain 79.90~fps. Both exceed the 25~fps source rate. Appendix~\ref{app:endpoint_runtime} specifies hardware, stage timings, and measurement boundaries.

Table~\ref{tab:language_runtime} measures language-response latency from received payloads. CT bypasses rendering and visual encoding, completing responses with 125 framewise positions in 1.168~s: comparable to sparse RGB and FastVID, and faster than dense RGB (4.499~s). RGB inputs are VVenC reconstructions. Timing starts after the observation window; Appendix~\ref{app:language_runtime} details the compact template and its full-set performance check.
\endgroup

\begin{table}[!htb]
\begingroup
\centering\small
\setlength{\tabcolsep}{4pt}
\caption{Mean language-receiver latency on 50 five-second STATE clips, batch one, two passes. RGB uses VVenC QP52. Prefill measures the language-model stage; time to first token (TTFT) and full response include payload decoding and input preparation. RTF is full-response latency divided by five seconds. CT uses the compact template (Appendix~\ref{app:language_runtime}).}
\label{tab:language_runtime}
\begin{tabular*}{\linewidth}{@{\extracolsep{\fill}}lrrrr@{}}
\toprule
Input & Prefill (ms)$\downarrow$ & TTFT (s)$\downarrow$ & Full response (s)$\downarrow$ & RTF$\downarrow$ \\
\midrule
Conferencing Tokens (SFT) & \textbf{61.3} & \textbf{0.658} & \textbf{1.168} & \textbf{0.234} \\
Sparse RGB (SFT) & 135.2 & 0.787 & 1.321 & 0.264 \\
FastVID RGB (SFT) & 66.4 & 0.732 & 1.270 & 0.254 \\
Dense RGB (unadapted) & 1,688.8 & 4.163 & 4.499 & 0.900 \\
\bottomrule
\end{tabular*}
\endgroup
\end{table}

\begingroup
We further compress viewing assets using quantization-aware training (QAT) at the representative 6~kbps-target tokenizer, keeping decoded dynamics fixed. Gaussian-attribute quantization, mixed-precision deformation weights, and entropy-coded appearance latents reduce the complete package from 4.312 to 0.395~MB ($10.9\times$), with slightly improved reconstruction metrics (Table~\ref{tab:receiver_assets}). Assets are reusable across calls; one transfer adds 1.755/0.878~kbps over 30/60 minutes. The language receiver needs no appearance asset. Appendix~\ref{app:receiver_assets} details compression and accounting.
\endgroup

\begin{table}[!htb]
\begingroup
\centering\small
\caption{Per-person viewing assets at the 6~kbps-target tokenizer. Separately trained full/QAT renderers share decoded dynamics and test frames; metrics equally average eight identities.}
\label{tab:receiver_assets}
\begin{tabular*}{\linewidth}{@{\extracolsep{\fill}}lrrrr@{}}
\toprule
Asset & Size (MB)$\downarrow$ & PSNR (dB)$\uparrow$ & SSIM$\uparrow$ & LPIPS$\downarrow$ \\
\midrule
Full & 4.312 & 29.490 & 0.87344 & 0.21086 \\
Compressed/QAT & \textbf{0.395} & \textbf{29.654} & \textbf{0.87346} & \textbf{0.20642} \\
\bottomrule
\end{tabular*}
\endgroup
\end{table}

\begingroup

The main results use entropy-context resets every $K=64$ frames. A tested $K=8$ option for loss-sensitive links raises mean dynamic bitrate by 7.7\% on the reconstruction sequences while shortening the longest tested post-loss hold from 2.56 to 0.32~s (Appendix~\ref{app:loss_recovery}).
\endgroup

\section{Conclusion}
We presented Conferencing Tokens, a compact representation of people in video conferencing that can be transmitted, reconstructed, and consumed directly by downstream models. Geometric initialization, rate--distortion learning, and causal entropy modeling establish a shared framewise decoding interface that connects to person-specific rendering and language models. Experiments show favorable reconstruction RD and meeting-state prediction accuracy close to original sparse RGB under matched adaptation, with more compact language inputs. Against the tested VVC-reconstructed inputs, the shared representation achieves higher accuracy at lower transmission rate. Endpoint throughput and asset measurements further characterize its practical communication costs. These findings support a broader role for communication representations as reusable model interfaces that carry transmitted information into downstream analysis. Extending this interface to other language-model backbones and continuous sliding-window analysis is a natural next step.

\clearpage
\section*{AI Use Statement}
In this work, we used generative AI tools to assist with language polishing, including obtaining manuscript feedback through the LLM feedback tool provided by ICLR. We also used generative AI tools to assist with training-data annotation and answer refinement. We have reviewed all AI-assisted work and revised the manuscript accordingly. We take responsibility for the final content of this work, including text, claims, or artifacts produced with the aid of generative AI.

\bibliography{references}
\bibliographystyle{iclr2027_conference}

\appendix
\section{Appendix}
\label{sec:appendix}

\subsection{Data and Implementation Details}
\label{app:experimental_setup}

\subsubsection{Data Construction and Splits}
\label{app:setup_data}
The candidate pool in Table~\ref{tab:clip_pool} contains 11,000 clips from five sources. Tokenizer admission retains 10,925 clips, yielding 76,757 training and 6,297 validation windows. Sampling follows natural window frequencies. The ten geometry-evaluation identities are excluded from tokenizer training. Grouping follows the source-specific rules in Table~\ref{tab:clip_pool}.

\begin{table}[htbp]
\centering
\small
\caption{Candidate train/validation counts, accepted totals, and source-specific grouping.}
\label{tab:clip_pool}
\begin{tabular}{@{}lrrrp{0.28\linewidth}@{}}
\toprule
Source & \shortstack{Candidate\\train} & \shortstack{Candidate\\val.} & \shortstack{Accepted\\total} & Grouping unit \\
\midrule
AMI~\citep{carletta2006ami} & 2,000 & 200 & 2,199 & Linked meetings/participants \\
CCDb+~\citep{deng2025ccdb} & 2,000 & 79 & 2,079 & Sessions/people \\
NeRSemble~\citep{kirschstein2023nersemble} & 2,000 & 200 & 2,200 & Person \\
Open3DFaceVid~\citep{song2026tdmmlm} & 1,000 & 100 & 1,099 & Synthetic prompt family \\
VFHQ~\citep{xie2022vfhq} & 3,000 & 421 & 3,348 & Source video \\
\midrule
Total & 10,000 & 1,000 & 10,925 & \\
\bottomrule
\end{tabular}
\end{table}

\paragraph{Language data.}
After filtering truncated responses and unusable inputs, the language data contain 13,426 question--answer pairs from 10,764 unique clips: 12,015 pairs from 9,795 clips for training and 1,411 pairs from 969 clips for validation, with no source-clip overlap. All five main SFT runs share 960 AI-generated replacement answers (877 training, 83 validation) and 12,466 original dense-RGB Qwen3-VL-8B teacher answers~\citep{bai2025qwen3vl}.

Replacement annotation uses deterministic sampling stratified by data source and original split. AI agents inspect the question and RGB frames with frame indices and timestamps, including uniformly sampled frames and frames near motion changes. Only answers are replaced; questions, videos, and splits remain unchanged. Annotation inputs exclude test answers and teacher/student predictions. Replacement answers are AI-generated and have not undergone comprehensive human validation.

\paragraph{Preprocessing and isolation.}
High-frame-rate videos are downsampled; training and motion losses use the actual frame intervals. Selected AMI training data have no meeting-group overlap with MeetingToM~\citep{wang2026meetingtom}, and training sources exclude CAER, CREMA-D, and FEC-Bench. Isolation follows data sources and meeting groups; comprehensive cross-source near-duplicate and pretrained-exposure checks have not been performed.

\subsubsection{Tokenizer Architecture and Training}
\label{app:setup_impl}
\paragraph{Tokenizer training.}
The final face-crop tokenizer family starts from the original converted SHeaP, an exact SVD factorization of its original local heads, and freshly initialized codec/entropy modules. Trainable modules are ViT blocks 10--11 (zero-based), local-output layer normalization, SVD analysis/synthesis projections and residuals, and entropy models. Original pose heads are frozen, with gradients propagated to the backbone. The visual encoder operates frame by frame, with temporal information used by the entropy models. Training uses 15 epochs, final-stage batch size 46, FP32, AdamW with frontend/codec learning rates $2\times10^{-7}/10^{-4}$, weight decay $10^{-4}$, gradient clipping 1, and seed 20260919. Final-stage $\lambda$ values are 12.5, 814, 7687, 24651, and 70000 in target-rate order. At epoch 10, the 3k run changes $\lambda$ from 50 to 12.5 and the 9k run from 253866 to 70000, continuing to epoch 15; the other three values remain unchanged. Supervision spans 16 frames; prefix context receives no gradient, invalid gaps break sequences, and tails use the last 16 frames.

\paragraph{Quantization and coding.}
The learned latent uses $k_t=\operatorname{round}(e_t/0.125)$ and $\hat e_t=0.125k_t$, with 16 unit-step hyperlatents. Synthesis reconstructs 100 expression, six eye-rotation, and two eyelid coordinates from this latent. Separate MLPs predict hyperprior mean/scale, with history-Transformer corrections. Physical root/neck/jaw rotations use fixed-reference SO(3) grids, while translation uses a coordinate grid. Initial rotation/translation steps are 0.0005/0.00005; four learned group multipliers lie in $[1/4,4]$. The entropy models use reconstructed history to condition symbol distributions. The hyperlatent factorized-logistic prior has fixed center zero and scale one.

\begin{table}[!htb]
\centering
\small
\caption{Tokenizer architecture. E/P denote histories of reconstructed latent/physical values.}
\label{tab:codec_spec}
\begin{tabular}{@{}lp{0.69\linewidth}@{}}
\toprule
Module & Specification \\
\midrule
Analysis / synthesis & Linear $768\to108$ (no bias) / $108\to108$ (original bias), each with a residual branch $x+\mathrm{SwiGLU}(\mathrm{LN}(x))$ of width $108\to216\to108$, whose output projection starts at zero. \\
SVD initialization & Stack original local heads as $W\in\mathbb{R}^{108\times768}$; retain full rank with $A=\sqrt{S}V^\top$, $B=U\sqrt{S}$, so $BA=W$. Residual output projections start at zero. \\
Hyperanalysis & LN and SwiGLU $108\to216\to16$; round with zero offset. \\
Hyper mean / scale & Separate $16\to128\to108$ SiLU MLPs; zero-initialized output layers. \\
E/P history & Last 16 frames, LN/SwiGLU input mapping to 128; two pre-LN Transformer layers, four heads, FFN 512/GELU, zero dropout; learned query/positions and final LN. \\
Distribution heads & Separate $128\to128\to108$ (E) or $128\to128\to12$ (P) SiLU heads for mean/log-scale; zero-initialized output layers. No P hyperprior. \\
\bottomrule
\end{tabular}
\end{table}

\paragraph{Streaming encode/decode protocol.}
History buffers retain up to 16 decoded frames; reset them and their validity masks at sequence start and every 64 frames. For each valid frame, encode/decode hyperlatents first, derive the latent-symbol distribution from them and the decoded E history, and then encode/decode $k_t$. Next derive the physical distribution from decoded P history and encode/decode the root, translation, neck, and jaw grid indices in that order, then finalize the shared per-frame range coder. Reconstruct $\hat e_t=0.125k_t$ and physical controls using inverse SO(3) reference coordinates, then append only reconstructed histories. The history query uses zero current-pose controls. Both sides use the same rounded integer centers and deterministic scale-table quantization. Per-frame coder finalization preserves frame boundaries, while the probability model still requires the decoded history since the latest reset. Language adaptation takes $[\hat e_t,\hat p_t]$ at this point; reconstruction additionally applies synthesis to $\hat e_t$ and merges the resulting local parameters with $\hat p_t$ before FLAME. No future observations enter either entropy model.

\paragraph{Dynamic payload accounting.}
\label{app:payload_accounting}
The measured bitrate is $R_{\mathrm{payload}}=8B_{\mathrm{coded}}/\tau$, where $B_{\mathrm{coded}}$ counts bytes for both branches and hyperlatents, including escapes, coder finalization, and padding. Experimental file containers, network transport overhead, and static receiver assets are excluded.

\paragraph{Tokenizer distortion.}
$D=D_{\mathrm{param}}+1.40283717(D_{\mathrm{local}}+D_{\mathrm{world}}+D_{\mathrm{velocity}})$. The direct non-expression groups in $D_{\mathrm{param}}$ have unit weights. Rotation losses are squared SO(3) angular errors normalized by squared RMS standard deviation; translation and eyelids use per-dimension standard-deviation-normalized MSE. Local/world vertex differences are divided by 0.01~m, squared, summed over XYZ, and averaged. Local velocity uses actual frame intervals and a 0.1~m/s normalization. The reference geometry and motion are cached SHeaP estimates.

\subsubsection{Language Adaptation Configuration}
\label{app:language_impl}
The implementation uses $d_e=108$, $d_p=12$, $d_z=16$, and $d_{\mathrm{LM}}=4096$. Each rate uses its 15-epoch tokenizer and a fresh Qwen3-VL-8B-Instruct~\citep{bai2025qwen3vl} adapter/LoRA. The linear $120\!\to\!4096$ adapter includes a learned missing-input embedding (approximately 0.50M parameters). LoRA covers attention query/key/value/output projections in blocks 0--34, with rank 16, $\alpha=32$, zero dropout, and approximately 14.91M parameters; block 35 remains frozen. AdamW uses adapter/LoRA learning rates $10^{-4}/(2\times10^{-5})$, weight decay 0.01, and clipping 1. Base weights use BF16; trainable weights, losses, and optimizer state use FP32. Physical/effective batch sizes are 2/16, with 751 updates per epoch for three epochs, seed 20260922, and constant learning rates. Answer-only cross-entropy includes EOS.

\subsection{Geometry and Reconstruction Evaluation}
\label{app:reconstruction}

\subsubsection{Renderer and Baseline Implementation}
\label{app:renderer_impl}
\paragraph{Renderer training.}
Each identity/operating-point renderer is trained from scratch with seed 0 for 150k steps, with evaluation every 5k steps. The renderer training objective sums RGB Huber loss ($\delta=0.1$), 40 times mouth Huber loss, 0.05 times VGG head-image loss (after 15k steps), and $\operatorname{mean}\|\operatorname{ReLU}(\mathrm{scale}-0.6)\|$. Deformation Adam uses learning rate $10^{-4}$ and $\beta=(0.9,0.999)$. Gaussian Adam rates are 0.0025/0.000125 for DC/remaining spherical harmonics, 0.05 for opacity, 0.005 for scale, and 0.001 for rotation, with $\epsilon=10^{-15}$.

The implementation maps \texttt{torso\_pose} to FLAME root rotation; neck is separate. Deformation conditions on 100 expression, three jaw, six eye, and two eyelid coordinates, plus canonical positional embeddings, and predicts Gaussian position/rotation/scale residuals.

\paragraph{Baselines.}
\label{app:baseline_impl}
VVenC uses commit \texttt{b1cfb2ad495a}, native $512\times512$, medium preset, GOP-8 low delay, and disabled reordering/lookahead/MCTF/BIM. QPs are 32, 37, 42, 47, 52, 57, plus 50, 60, and 63. DCVC-UF uses commit \texttt{cbdae87a5445}, official CVPR2026 image/low-delay video checkpoints, skip 0.15, QPs 0/1/2/4, and reset interval 64. FV2V uses the OSFW implementation (commit \texttt{9511d25a841a}, Vox256NewSPADE), Lanczos downsampling to $256\times256$ and bicubic upsampling to $512\times512$, VTM 22.2 initial-frame coding, and differential Exp-Golomb/adaptive arithmetic coding of 57 motion parameters. Li et al.\ '25$^*$ (adapted) codes the first $D\in\{10,20,30,40,50\}$ expression coordinates plus 20 other parameters with 10-bit quantization and DPCM/adaptive Rice coding, with a dedicated renderer per point.

\subsubsection{Evaluation and Checkpoint Selection}
\label{app:reconstruction_eval}
\paragraph{Data and metrics.}
Reconstruction uses Obama, id1, id2, id4, id5, id6, id7, and id8 from NeRFBlendShape~\citep{gao2022nerfblendshape}, with $512\times512$ preprocessing, SAM~3~\citep{carion2025sam3} foreground alpha, and SHeaP parameters. The final 500 frames per sequence form the test set; the remainder train its renderer (1,901 frames for Obama).

All methods share frame IDs, train/test splits, white-background compositing, and fixed ground-truth upper-body masks. GT is alpha-composited onto white and rounded to uint8; decoded RGB is clamped and rounded to uint8. PSNR uses full-range floating BT.709 YUV420 with 2-by-2 box chroma downsampling, all-four-pixel foreground support for chroma, and Y:U:V MSE weights 4:1:1; RGB SSIM~\citep{wang2004ssim} uses a 7-by-7-eroded foreground mask, and spatial LPIPS~\citep{zhang2018lpips} uses VGG with foreground masking. Results are macro-averaged across people. Proposed and Li et al.\ '25$^*$ renderers, including temporal ablations, follow the rule below.

\paragraph{Renderer checkpoint selection.}
\label{app:checkpoint_selection}
For each identity, method, and operating point, checkpoint selection uses the last 50 frames of its original renderer training interval (Table~\ref{tab:selection_frames}). These frames belong to the training interval and are disjoint from the final 500 test frames. The selection criterion is maximum arithmetic-mean PSNR over these 50 frames among 30 checkpoints from 5k to 150k steps at 5k intervals, with ties resolved in favor of the earlier step. The same selected checkpoint supplies test PSNR, SSIM, LPIPS, and qualitative reconstructions. E+P at 6~kbps uses the matching main renderer and selection. Tables~\ref{tab:selected_steps} and~\ref{tab:temporal_renderer_details} report the selected steps.

\begin{table}[!htb]
\centering\small
\caption{Inclusive source-frame IDs for training-subset selection and final testing. Every selection interval contains 50 previously trained-on frames; every test interval contains 500 frames.}
\label{tab:selection_frames}
\begin{tabular}{@{}lrr@{}}
\toprule
Identity & Training selection & Test \\
\midrule
Obama & 1851--1900 & 1901--2400 \\
ID 1 & 2704--2753 & 2754--3253 \\
ID 2 & 2891--2940 & 2941--3440 \\
ID 4 & 3094--3143 & 3144--3643 \\
ID 5 & 2450--2499 & 2500--2999 \\
ID 6 & 2450--2499 & 2500--2999 \\
ID 7 & 3496--3545 & 3546--4045 \\
ID 8 & 3047--3096 & 3097--3596 \\
\bottomrule
\end{tabular}
\end{table}

\begin{table}[!htb]
\centering\small
\setlength{\tabcolsep}{3pt}
\caption{Selected renderer steps in thousands. Proposed columns are target kbps; Li columns are expression dimensions. All entries use the same training-subset PSNR rule.}
\label{tab:selected_steps}
\begin{tabular}{@{}lrrrrrrrrrr@{}}
\toprule
& \multicolumn{5}{c}{Proposed} & \multicolumn{5}{c}{Li et al.\ '25$^*$} \\
\cmidrule(lr){2-6}\cmidrule(l){7-11}
Identity & 3 & 4.5 & 6 & 7.5 & 9 & 10 & 20 & 30 & 40 & 50 \\
\midrule
Obama & 90 & 145 & 145 & 125 & 140 & 145 & 145 & 140 & 145 & 145 \\
ID 1 & 145 & 150 & 140 & 140 & 130 & 145 & 135 & 85 & 125 & 135 \\
ID 2 & 95 & 140 & 135 & 145 & 145 & 145 & 150 & 145 & 130 & 120 \\
ID 4 & 100 & 125 & 140 & 120 & 145 & 65 & 115 & 130 & 135 & 135 \\
ID 5 & 135 & 130 & 150 & 125 & 135 & 130 & 135 & 135 & 120 & 115 \\
ID 6 & 125 & 115 & 145 & 125 & 110 & 130 & 125 & 125 & 150 & 150 \\
ID 7 & 70 & 110 & 140 & 40 & 50 & 50 & 55 & 55 & 125 & 150 \\
ID 8 & 110 & 150 & 150 & 130 & 125 & 150 & 140 & 140 & 150 & 150 \\
\bottomrule
\end{tabular}
\end{table}

\subsubsection{Per-Subject BD-PSNR Results}
\label{app:bd_psnr}
We compare Proposed with the adapted Li et al.\ '25$^*$ baseline using all five measured operating points per method and subject. For each subject, piecewise cubic Hermite interpolation (PCHIP) models PSNR as a function of natural-log bitrate. We integrate the difference (Proposed minus baseline) over that subject's common log-rate interval and divide by its width, without extrapolation. The reported $+0.5344$~dB is the equal mean of the eight subject-level integrals in Table~\ref{tab:bd_psnr}.

\begin{table}[!htb]
\centering
\small
\caption{BD-PSNR against Li et al.\ '25$^*$, with per-subject integration intervals.}
\label{tab:bd_psnr}
\begin{tabular}{@{}lrr@{}}
\toprule
Subject & Common interval (kbps) & BD-PSNR (dB) \\
\midrule
Obama & 5.6400--8.6732 & $+0.2946$ \\
ID 1 & 5.0544--9.1516 & $+1.1442$ \\
ID 2 & 4.9204--9.0456 & $+0.5931$ \\
ID 4 & 5.2308--8.7028 & $+1.2061$ \\
ID 5 & 5.4088--8.6960 & $-0.0199$ \\
ID 6 & 5.5128--8.4780 & $+0.3116$ \\
ID 7 & 5.5520--9.7364 & $+0.8547$ \\
ID 8 & 5.0384--8.7500 & $-0.1090$ \\
\midrule
Equal-weight mean & --- & $+0.5344$ \\
\bottomrule
\end{tabular}
\end{table}

\subsubsection{Static Receiver Assets}
\label{app:receiver_assets}
\begingroup
\paragraph{Compression configuration and accounting.}
For the compressed assets in Table~\ref{tab:receiver_assets}, a one-dimensional static spherical-harmonic latent is decoded to 45 non-DC coefficients of the degree-three representation. Direct Gaussian attributes use seven-bit quantization, and deformation-network weights use mixed 4/5/8-bit precision. Fake quantization is active from the first update and calibrated from the current weights and attributes; learned latent symbols are entropy coded. Shape remains fixed, and optimization uses FP32 master parameters and optimizer state. Each renderer is trained from scratch for 150k updates using the objective in Appendix~\ref{app:renderer_impl}. Checkpoint selection evaluates the actual quantized package using the training-subset PSNR rule in Appendix~\ref{app:checkpoint_selection}.

Asset size includes static shape, Gaussian attributes, deformation weights, attribute decoders, entropy-coding metadata, and serialization overhead, excluding shared runtime resources and training state. Sizes use decimal MB. Table~\ref{tab:receiver_assets} evaluates this compressed configuration at the representative operating point; Figure~\ref{fig:reconstruction_rd} uses the original multirate renderers.

\paragraph{Registration and later calls.}
The registered appearance is driven by motion from subsequent calls. Evaluation uses the held-out registration frames specified in Table~\ref{tab:selection_frames}. In one representative run, the complete offline training process took approximately 99 minutes using 3,144 registration frames (about 126 seconds at 25~fps). Asset creation precedes live connection setup.

\paragraph{Amortized communication cost.}
For one asset transfer per identity and viewing receiver, the total rate over $\tau$ seconds is $R_{\mathrm{total}}=R_{\mathrm{dynamic}}+8B_A/(1000\tau)$ in kbps, where $B_A$ is the compressed package size in bytes. Table~\ref{tab:asset_amortization} uses the mean package size reported in Table~\ref{tab:receiver_assets} and the 5.257~kbps mean dynamic rate of the eight reconstruction sequences. It separates the amortized asset contribution from the combined communication cost.
\endgroup

\begin{table}[!htb]
\begingroup
\centering\small
\caption{Appearance-asset amortization for one transfer per identity/receiver. Total includes the 5.257~kbps mean dynamic stream of the eight reconstruction sequences.}
\label{tab:asset_amortization}
\begin{tabular}{@{}rrr@{}}
\toprule
Use duration (min) & Amortized asset rate (kbps)$\downarrow$ & Total rate (kbps)$\downarrow$ \\
\midrule
10 & 5.265 & 10.523 \\
30 & 1.755 & 7.013 \\
60 & 0.878 & 6.135 \\
\bottomrule
\end{tabular}\par
\endgroup
\end{table}

\subsubsection{Temporal Entropy-Context Ablation}
\label{app:temporal_evaluation}
\paragraph{Configurations.}
The four history configurations in Section~\ref{sec:temporal_modeling_evaluation} share 15 training epochs, seed 20260919, final batch size 46, face-crop data, distortion loss, and SHeaP/SVD initialization described in Appendix~\ref{app:setup_impl}. History masking preserves capacity and the current-frame hyperprior.

\paragraph{Independent geometry.}
The ten identities are excluded from tokenizer training: development 030, 226, 227, 124, 097; final test 175, 085, 018, 038, 240. Final-test geometry does not select tokenizer weights. COLMAP~\citep{schoenberger2016sfm,schoenberger2016mvs} reconstructs reference geometry independently from NeRSemble multiview images. Evaluation covers 58 frames, excluding the same two occluded frames of identity 097 for every model. Each model/frame receives its own seven-DoF similarity fit (scale, rotation, translation), initialized from its landmarks and refined by similarity ICP using a fixed-seed sample of 512 points. All eligible COLMAP points are scored by nearest-face-triangle distance in mm, averaged over points, frames, then identities. Intrinsic local meshes remove root, neck, and translation effects, so this tests shape rather than pose. Teacher-derived transforms are not used for this metric. Table~\ref{tab:temporal_geometry_details} retains separate development/test means. Rates count combined payload and escape bytes at a 25-fps equivalent, excluding shape and headers; geometry and renderer rates refer to different sequences.

\begin{table}[t]
\centering\small
\setlength{\tabcolsep}{3pt}
\caption{History-ablation geometry by split: distance $D$ (mm) and measured 25-fps-equivalent payload rate $R$ (kbps). Dev/Test average five identities each; All averages ten.}
\label{tab:temporal_geometry_details}
\begin{tabular}{lrrrrrrrr}
\toprule
& \multicolumn{2}{c}{No history} & \multicolumn{2}{c}{E history} & \multicolumn{2}{c}{P history} & \multicolumn{2}{c}{E+P history} \\
Split & $D$ & $R$ & $D$ & $R$ & $D$ & $R$ & $D$ & $R$ \\
\midrule
Dev & 1.7313 & 6.760 & 1.7319 & 6.233 & 1.7322 & 6.215 & 1.7336 & 5.618 \\
\midrule
Test & 1.9655 & 6.659 & 1.9684 & 6.089 & 1.9681 & 6.173 & 1.9632 & 5.568 \\
\midrule
All & 1.8484 & 6.710 & 1.8501 & 6.161 & 1.8501 & 6.194 & 1.8484 & 5.593 \\
\bottomrule
\end{tabular}
\end{table}

\paragraph{Reconstruction.}
ID~1 and ID~2 use 2,754 and 2,941 training frames, respectively, with the final 500 frames per identity used for evaluation. Dedicated renderers follow Appendix~\ref{app:renderer_impl} and the checkpoint rule in Appendix~\ref{app:checkpoint_selection}; the 6~kbps-target E+P configuration uses its matching main renderer. Table~\ref{tab:temporal_renderer_details} reports the per-identity results.

\begin{table}[t]
\centering\small
\setlength{\tabcolsep}{3pt}
\caption{Per-identity history-ablation results after training-subset PSNR selection. Steps are in thousands. These rows supply the two-identity averages in Figure~\ref{fig:temporal_modeling}. Rates are kbps.}
\label{tab:temporal_renderer_details}
\begin{tabular}{llrrrrr}
\toprule
ID & History & Step & Rate & PSNR & SSIM & LPIPS \\
\midrule
1 & No history & 145 & 6.1772 & 28.7532 & 0.8306 & 0.1962 \\
1 & E history & 140 & 5.6924 & 29.1029 & 0.8381 & 0.1889 \\
1 & P history & 140 & 5.7796 & 28.8323 & 0.8335 & 0.1930 \\
1 & E+P history & 140 & 5.2920 & 28.8857 & 0.8360 & 0.1912 \\
\midrule
2 & No history & 115 & 6.2816 & 27.5758 & 0.7932 & 0.2845 \\
2 & E history & 135 & 5.8716 & 27.6449 & 0.7952 & 0.2784 \\
2 & P history & 140 & 5.8124 & 27.1628 & 0.7907 & 0.2824 \\
2 & E+P history & 135 & 5.3068 & 27.3977 & 0.7935 & 0.2783 \\
\bottomrule
\end{tabular}
\end{table}

\subsection{Runtime and Recovery Measurements}
\label{app:runtime}
\subsubsection{Sender and Viewing Receiver}
\label{app:endpoint_runtime}
\begingroup
Measurements use one identity, 500 consecutive held-out frames, the representative tokenizer, a full FP32 appearance asset, and $512\times512$ rendering. Both endpoints run separately on an RTX~5880 Ada (48~GB), with two CPU threads, one inter-op thread, FP32 execution, and batch size one. History and reset lengths are 16 and 64 frames. Sender timing spans RGB frames and crop coordinates in host RAM to entropy-coded payloads in RAM, including preprocessing, encoding, camera conversion, quantization, and history updates. Receiver timing spans received payloads to rendered RGB8 frames in host RAM, including entropy decoding, control recovery, deformation, and rendering. Face localization, network transfer, disk I/O, and physical display lie outside these boundaries.

Table~\ref{tab:endpoint_stages} reports separately synchronized stage means. The continuous throughput reported in Section~\ref{sec:practical_costs} uses a separate 500-frame pass per endpoint after eight warmup frames, without source-rate pacing and with synchronization only at whole-pass boundaries. It therefore avoids the per-stage synchronization overhead of the breakdown.
\endgroup

\begin{table}[!htb]
\begingroup
\centering\small
\caption{Sender and viewing-receiver stage means over 500 frames (ms/frame). These synchronized stage measurements are distinct from continuous throughput.}
\label{tab:endpoint_stages}
\begin{tabular}{@{}lrr@{}}
\toprule
Stage & Sender$\downarrow$ & Viewing receiver$\downarrow$ \\
\midrule
Preprocessing & 5.84 & --- \\
Encoding / deformation & 16.96 & 4.02 \\
Entropy coding / decoding + recovery & 11.05 & 6.68 \\
Gaussian rendering & --- & 2.22 \\
Transfers and output & 0.66 & 0.45 \\
\midrule
Sum of stage means & 34.51 & 13.36 \\
\bottomrule
\end{tabular}\par
\endgroup
\end{table}

\subsubsection{Language Receiver}
\label{app:language_runtime}
\begingroup
All interfaces use the same 50 five-second STATE clips, questions, and transcripts, with two measured passes, batch size one, an RTX~5880 Ada, and two CPU threads. Frozen Qwen weights use BF16; adapter/LoRA weights and CT entropy calculations use FP32. Greedy generation ends at EOS or 96 new tokens, allowing each model's answer length to vary. After model, kernel, and coding-table warmup, every request freshly decodes coded bytes in receiver RAM, without reusing decoded inputs, embeddings, or prefix KV caches. Timing covers decoding, input preparation, visual encoding or the CT adapter, prefill, and answer generation; observation, sender processing, network transfer, and model loading precede this interval.

RGB inputs use VVenC QP52 reconstructions. Mean dynamic rates over this 50-clip set are 6.614~kbps for CT and 7.920~kbps for VVenC. Table~\ref{tab:language_runtime_stages} supplements the aggregate latency results with context lengths and stage means. For the additional reduced-resolution RGB control, TTFT is 0.675~s, complete-answer time is 1.200~s, and RTF is 0.240.

\paragraph{Compact input template.}
The timing template removes 378 repeated timestamp tokens and 124 internal boundary tokens, retaining an outer boundary pair and all 125 frame embeddings, validity masks, ordering, and surviving multimodal positions. Mean prefill length falls from 839.3 to 337.3 on the latency set. Table~\ref{tab:compact_template_performance} compares the two templates on all 589 STATE examples at 6.30~kbps, fixing model weights, questions, transcripts, decoded inputs, and generation settings. Table~\ref{tab:understanding_performance} uses the original template; latency measurements use the compact template.
\endgroup

\begin{table}[!htb]
\begingroup
\centering\small
\caption{Full-set STATE performance of the original and compact CT input templates. The compact template is identical to the one used in the latency measurements.}
\label{tab:compact_template_performance}
\begin{tabular}{@{}lrrr@{}}
\toprule
Template & Correct / 589 & Accuracy (\%)$\uparrow$ & Macro-F1 (\%)$\uparrow$ \\
\midrule
Original & 349 & 59.25 & 21.91 \\
Compact & 339 & 57.56 & 23.69 \\
\bottomrule
\end{tabular}\par
\endgroup
\end{table}

\begin{table}[!htb]
\begingroup
\centering\small
\setlength{\tabcolsep}{2pt}
\caption{Language-receiver input lengths and stage means (ms, lower is better). All RGB inputs use VVenC QP52; all models use SFT except dense RGB. Modality counts exclude text and controls, which are included in total prefill positions. Preparation includes frame selection, conversion, processing, and transfer; vision/interface includes token compression. Prefill + selection adds first-token selection to the model-only prefill in Table~\ref{tab:language_runtime}; generation covers the remaining answer. Aggregate latency uses independent wall-clock measurements.}
\label{tab:language_runtime_stages}
\begin{tabular*}{\linewidth}{@{\extracolsep{\fill}}lrrrrrrr@{}}
\toprule
Input & \shortstack{Modality\\positions} & \shortstack{Total prefill\\positions} & Decode & Prep. & \shortstack{Vision/\\interface} & \shortstack{Prefill +\\selection} & Generation \\
\midrule
CT (compact) & 125 & 337.3 & 521.89 & 74.33 & 0.46 & 61.51 & 509.28 \\
Sparse RGB & 720 & 970.3 & 331.37 & 277.15 & 42.69 & 135.42 & 534.79 \\
FastVID RGB & 125 & 375.3 & 334.60 & 276.85 & 53.46 & 66.54 & 538.77 \\
Reduced-res. RGB & 125 & 375.3 & 334.40 & 243.84 & 29.91 & 66.84 & 525.17 \\
Dense RGB & 9,072 & 9,786.3 & 337.87 & 1,584.29 & 551.25 & 1,689.30 & 336.11 \\
\bottomrule
\end{tabular*}\par
\endgroup
\end{table}

\subsubsection{Entropy-Context Reset and Loss Recovery}
\label{app:loss_recovery}
\begingroup
We vary the history-reset interval $K\in\{64,32,16,8,1\}$ with fixed tokenizer weights and absolute quantized symbols, using the final 500 frames of all eight reconstruction identities at 25~fps. The range coder is finalized per frame; only probability-history conditioning changes. All settings use common FP32 CPU probability calculations and recover the same latent, hyperlatent, and physical symbols. Rates follow Appendix~\ref{app:payload_accounting}.

Recovery tests remove one frame payload at the beginning, middle, or end of a complete reset cycle for each $K>1$, plus one loss for $K=1$, giving 13 cases on one identity. The receiver holds the last valid reconstruction and skips history-dependent payloads until the next scheduled reset, with the sender stream unchanged. Symbols decoded from that reset onward exactly match the no-loss reference. Table~\ref{tab:reset_recovery} reports mean rate and the longest observed hold, including the lost frame.
\endgroup

\begin{table}[!htb]
\begingroup
\centering\small
\caption{History-reset tradeoff with fixed symbols. Rate equally averages eight identities; hold time comes from single-frame-loss tests on one identity.}
\label{tab:reset_recovery}
\begin{tabular}{@{}rrrr@{}}
\toprule
Reset interval $K$ & Mean rate (kbps)$\downarrow$ & Rate change (\%) & Max. tested hold (s)$\downarrow$ \\
\midrule
64 & 5.257 & 0.00 & 2.56 \\
32 & 5.318 & 1.15 & 1.28 \\
16 & 5.439 & 3.45 & 0.64 \\
8 & 5.663 & 7.72 & 0.32 \\
1 & 8.710 & 65.67 & 0.04 \\
\bottomrule
\end{tabular}\par
\endgroup
\end{table}

\subsection{Understanding Evaluation}
\label{app:setup_eval}

\subsubsection{Inputs, Sampling, and Scoring}
For the STATE comparison in Section~\ref{sec:experimental_setup}, eleven examples are excluded because of missing usable faces, boundary crops, back-facing subjects, or multiple-person ambiguity. RGB uses the full closeup, while tokens use a fixed center/face crop. Inputs contain the target-agent designation and task text without audio. Accuracy and unweighted class-macro F1 are percentages. Greedy decoding uses at most 96 new tokens and the official JSON output format, without chain-of-thought repair.

\paragraph{Sampling and cost.}
Sparse RGB uses ten frames at 2~fps; dense RGB uses 125 frames at 25~fps, duplicating the final frame to reach 126. RGB is resized from $720\times576$ to $384\times307$ and black-padded to $384\times384$. Timestamp/control structure is retained, and shared-text three-axis positions align with dense RGB. Modality input-position counts exclude timestamps, control, text, and generated outputs. Rates in Table~\ref{tab:understanding_performance} are computed over the common 2,945-second duration. Sparse/dense VVenC inputs share the complete elementary stream, including codec headers; Conferencing Tokens count entropy-coded payload as defined in Section~\ref{sec:temporal_tokenizer}.

\subsubsection{Matched Adaptation and Compact RGB Controls}
\label{app:matched_controls}
\begingroup
The sparse-RGB and transcript-only controls start from the same Qwen3-VL-8B base model and use the same training QA pairs, source splits, and answers as CT. They follow the three-epoch training budget and final-checkpoint protocol in Appendix~\ref{app:language_impl}. Sparse RGB receives ten uniformly sampled frames per five-second window; transcript-only SFT retains the question, transcript, and answer target while removing visual input. The same RGB-adapted weights are used for original videos, VVenC reconstructions, and compact pixel inputs.

\paragraph{Compact pixel inputs.}
We use the VidCom2/Qwen3 adaptation of FastVID~\citep{shen2025fastvid} (commit \texttt{a85d485}). It replaces attention-based saliency with L2 token-norm saliency, merges the sparse visual sequence to 125 positions, and retains matching DeepStack anchors. Nonvisual token IDs and native text positions are retained while cache indices are compacted. The reduced-resolution control resizes the same ten frames to $160\times160$, also yielding 125 visual positions. For VVenC inputs, both controls extract fresh visual features from reconstructed frames at each QP.
\endgroup

\subsubsection{Language Adaptation of Coded Facial Parameters}
\label{app:coded_parameter_language}
We adapt parameters coded by Li et al.\ '25$^*$~\citep{li2026lightweight} for language input at D10 and D50. Inputs are the original SHeaP/FLAME parameters after the current camera-coordinate conversion and Li encoding/decoding, rather than parameters recovered by the Proposed geometry head. Adaptation uses the same training QA targets, affine adapter, attention-LoRA configuration, initialization, and training budget as CT (Appendix~\ref{app:language_impl}), with final checkpoints. The coded parameters occupy the same 120-dimensional input layout, zero-filling discarded expression coordinates and excluding static shape. Evaluation uses the same 589 STATE examples and retains the existing 11 exclusions. Rates in Table~\ref{tab:coded_parameter_language} measure dynamic payload; each input uses 125 modality positions.

\begin{table}[!htb]
\centering
\small
\setlength{\tabcolsep}{3pt}
\caption{Language adaptation of coded facial parameters and Conferencing Tokens on STATE ($N=589$). All rates are measured dynamic payload rates. Adapted Li et al.\ '25$^*$ denotes our language adaptation of the coded parameter inputs.}
\label{tab:coded_parameter_language}
\begin{tabular*}{\linewidth}{@{\extracolsep{\fill}}lrrrr@{}}
\toprule
Representation / setting & \shortstack{Measured payload\\rate (kbps)$\downarrow$} & \shortstack{STATE\\accuracy (\%)$\uparrow$} & \shortstack{Macro-F1\\(\%)$\uparrow$} & \shortstack{Modality input\\positions$\downarrow$} \\
\midrule
Adapted Li et al.\ '25$^*$ (D10) & 4.515 & 55.86 & 20.05 & 125 \\
Adapted Li et al.\ '25$^*$ (D50) & 11.233 & 58.57 & 21.11 & 125 \\
\midrule
Proposed ($\lambda=12.5$) & 4.24 & 58.57 & 22.35 & 125 \\
Proposed ($\lambda=814$) & 5.02 & 54.84 & 20.52 & 125 \\
Proposed ($\lambda=7687$) & 6.30 & 59.25 & 21.91 & 125 \\
Proposed ($\lambda=24651$) & 7.71 & 57.89 & 21.00 & 125 \\
Proposed ($\lambda=70000$) & 10.41 & 58.74 & 23.13 & 125 \\
\bottomrule
\end{tabular*}
\end{table}

With mismatched person inputs, accuracy decreases to 44.14\% for D10 and 41.43\% for D50, indicating that the coded parameter inputs also contribute to prediction.

\subsubsection{Paired Statistical Comparisons}
\label{app:paired_statistics}
\begingroup
All comparisons use the same 589 questions from ten meeting groups. The majority-label baseline (active engagement, 225 examples) obtains 38.20\% accuracy and 7.90\% macro-F1. We compute 95\% percentile intervals for paired differences by resampling complete meeting groups with replacement 5,000 times (seed 20261107), retaining all questions within each sampled group. Macro-F1 averages all seven classes, assigning zero when a class F1 denominator is zero. The exact two-sided McNemar test operates on discordant question-level correctness; reported $p$ values are unadjusted.

Table~\ref{tab:paired_statistics} reports accuracy differences between the representative CT model and each comparator. The corresponding macro-F1 difference against transcript-only SFT is $+7.77$ percentage points, with a 95\% interval of $[4.64,10.35]$.
\endgroup
\begin{table}[!htb]
\begingroup
\centering\small
\setlength{\tabcolsep}{4pt}
\caption{Paired STATE accuracy differences in percentage points: representative CT minus each comparator. Intervals resample meeting groups; McNemar $p$ values use question-level pairs.}
\label{tab:paired_statistics}
\begin{tabular*}{\linewidth}{@{\extracolsep{\fill}}lrrr@{}}
\toprule
Comparator & Acc. difference & 95\% interval & $p$ \\
\midrule
Original sparse RGB (unadapted) & $+0.85$ & $[-1.54,3.32]$ & 0.657 \\
Original dense RGB (unadapted) & $+0.85$ & $[-1.16,2.98]$ & 0.644 \\
Transcript only (unadapted) & $+11.71$ & $[6.69,16.03]$ & $1.10\times10^{-8}$ \\
Original sparse RGB (SFT) & $+0.68$ & $[-1.08,2.86]$ & 0.716 \\
Transcript only (SFT) & $+17.66$ & $[10.83,23.86]$ & $2.92\times10^{-16}$ \\
Original FastVID (SFT) & $+1.87$ & $[-1.26,4.97]$ & 0.294 \\
Original reduced-resolution RGB (SFT) & $+5.43$ & $[2.25,10.00]$ & 0.00199 \\
VVenC QP63 sparse RGB (SFT) & $+17.15$ & $[10.53,24.17]$ & $4.16\times10^{-13}$ \\
VVenC QP63 FastVID (SFT) & $+23.60$ & $[13.60,31.69]$ & $3.40\times10^{-19}$ \\
VVenC QP63 reduced-resolution RGB (SFT) & $+12.90$ & $[5.56,19.38]$ & $1.15\times10^{-8}$ \\
VVenC QP52 sparse RGB (SFT) & $+6.11$ & $[3.28,9.56]$ & 0.00061 \\
VVenC QP52 FastVID (SFT) & $+5.26$ & $[2.35,8.78]$ & 0.00455 \\
VVenC QP52 reduced-resolution RGB (SFT) & $+4.41$ & $[1.96,7.05]$ & 0.013 \\
VVenC QP50 sparse RGB (SFT) & $+3.57$ & $[0.00,8.36]$ & 0.044 \\
VVenC QP50 FastVID (SFT) & $+3.74$ & $[-0.17,8.05]$ & 0.035 \\
VVenC QP50 reduced-resolution RGB (SFT) & $+3.90$ & $[1.17,6.91]$ & 0.033 \\
\bottomrule
\end{tabular*}\par
\endgroup
\end{table}

\subsubsection{Input-Dependence Diagnostics}
\label{app:input_dependence}
Table~\ref{tab:input_dependence} uses the main models: the 15-epoch tokenizer and three-epoch SFT model at update 2,253 for each rate. Cross-session mismatch fixes the model weights, question, transcript, target-agent designation, and positional structure, replacing only the complete 125-frame person-token sequence and validity mask with those from another session. A hash of the clip ID determines the donor without outcome-based selection. At $\lambda=7687$ (6.30~kbps), the paired accuracy decrease is 18.51 percentage points, with a 95\% interval of [14.77, 22.18] from 5,000 bootstraps over meeting groups.

\begin{table}[!htb]
\centering
\small
\caption{Input dependence on STATE with fixed weights within each row. Each pair reports accuracy / macro-F1 (\%). Mismatch replaces the person sequence across sessions; hard-off blocks attention access to visual keys/values.}
\label{tab:input_dependence}
\begin{tabular}{@{}rrrr@{}}
\toprule
$\lambda$ & Matched & Mismatched & Hard-off \\
\midrule
12.5 & 58.57 / 22.35 & 44.48 / 17.28 & 12.39 / 6.80 \\
814 & 54.84 / 20.52 & 42.28 / 16.44 & 9.68 / 4.64 \\
7687 & 59.25 / 21.91 & 40.75 / 15.29 & 11.38 / 6.25 \\
24651 & 57.89 / 21.00 & 40.92 / 14.46 & 17.49 / 8.33 \\
70000 & 58.74 / 23.13 & 42.11 / 14.87 & 54.50 / 21.28 \\
\bottomrule
\end{tabular}
\end{table}

Hard-off blocks nonvisual queries from attending to visual keys/values in all 36 layers during prefill and generation, retaining the inputs and modality positions; this differs from text-only inference. \begingroup
Independently trained adapter/LoRA weights produce different class preferences under hard-off, including focused listening and active engagement at $\lambda=70000$. On ten examples at each of the 6.30 and 10.41~kbps points, replacing person inputs leaves hard-off scores and answers unchanged, verifying the mask's input isolation on these examples. The independently trained transcript-only SFT model provides the matched-training control in Table~\ref{tab:understanding_performance}.
\endgroup

\subsubsection{Class-Level STATE Results}
\label{app:class_results}
\begingroup
Table~\ref{tab:state_perclass} groups unadapted RGB references and matched-SFT controls alongside the CT input-mismatch diagnostic. Focused listening and active engagement account for 579/589 CT predictions and 571/589 original sparse-RGB SFT predictions.
\endgroup

\begin{table}[!htb]
\centering\small
\setlength{\tabcolsep}{2pt}
\caption{STATE per-class F1 (\%, higher is better) on 589 examples. Support is the true-label count. VVenC uses QP52; CT uses 6.30~kbps. Mismatched changes only the CT person sequence across sessions, with weights fixed.}
\label{tab:state_perclass}
\label{tab:state_perclass_sft}
\begin{tabular*}{\linewidth}{@{\extracolsep{\fill}}lrrrrrrrr@{}}
\toprule
& & \multicolumn{2}{c}{Unadapted RGB} & \multicolumn{4}{c}{Matched SFT} & \\
\cmidrule(lr){3-4}\cmidrule(lr){5-8}
Class & Support & Sparse & Dense & \shortstack{Original\\sparse RGB} & \shortstack{VVenC\\sparse RGB} & \shortstack{Transcript\\only} & CT & \shortstack{CT\\mismatched} \\
\midrule
Disengaged withdrawal & 49 & 17.91 & 13.56 & 10.53 & 16.67 & 3.77 & 0.00 & 0.00 \\
Hesitation & 36 & 13.64 & 5.26 & 5.26 & 0.00 & 14.81 & 5.00 & 10.00 \\
Confused bewilderment & 27 & 0.00 & 0.00 & 0.00 & 0.00 & 0.00 & 0.00 & 0.00 \\
Cognitive conflict & 28 & 6.90 & 0.00 & 0.00 & 0.00 & 0.00 & 0.00 & 0.00 \\
Supportive endorsement & 56 & 6.67 & 0.00 & 9.52 & 9.68 & 0.00 & 6.45 & 0.00 \\
Focused listening & 168 & 63.86 & 63.24 & 62.94 & 59.03 & 22.33 & 64.67 & 43.74 \\
Active engagement & 225 & 74.36 & 74.61 & 75.89 & 68.88 & 58.06 & 77.23 & 53.28 \\
\midrule
Macro-F1 & --- & 26.19 & 22.38 & 23.45 & 22.04 & 14.14 & 21.91 & 15.29 \\
\bottomrule
\end{tabular*}\par
\smallskip
\begin{minipage}{\linewidth}
\footnotesize CT prediction counts in class order are 0, 4, 0, 0, 6, 299, and 280 (589 total).
\end{minipage}
\end{table}

\subsubsection{Cross-Scenario Emotion Classification}
\label{app:understanding_transfer}
Table~\ref{tab:understanding_transfer} evaluates a fixed CREMA-D~\citep{cao2014cremad} subset of 337 examples and 146 input-QC-selected CAER~\citep{lee2019caer} examples from FEC-Bench~\citep{zhao2026fecbench}, using the main experimental configuration (Section~\ref{sec:experimental_setup}).

\begin{table}[!htb]
\centering
\small
\caption{Cross-scenario classification performance (\%). Proposed row labels give the measured STATE payload rates for the corresponding tokenizer operating points.}
\label{tab:understanding_transfer}
\begin{tabular}{@{}lrrrr@{}}
\toprule
& \multicolumn{2}{c}{CREMA-D (337)} & \multicolumn{2}{c}{FEC-Bench CAER (146)} \\
\cmidrule(lr){2-3}\cmidrule(l){4-5}
Input (STATE kbps) & Acc. & Macro-F1 & Acc. & Macro-F1 \\
\midrule
Sparse RGB (unadapted) & 36.50 & 33.64 & 48.63 & 30.35 \\
Dense RGB (unadapted) & 33.53 & 31.36 & 53.42 & 35.39 \\
Proposed (4.24) & 19.58 & 10.28 & 37.67 & 16.21 \\
Proposed (5.02) & 19.88 & 10.57 & 36.30 & 17.04 \\
Proposed (6.30) & 20.47 & 12.25 & 36.30 & 15.17 \\
Proposed (7.71) & 21.96 & 14.75 & 34.93 & 15.60 \\
Proposed (10.41) & 20.77 & 12.69 & 36.30 & 14.30 \\
\bottomrule
\end{tabular}
\end{table}

\begin{figure}[!htb]
\centering
\includegraphics[width=0.97\linewidth]{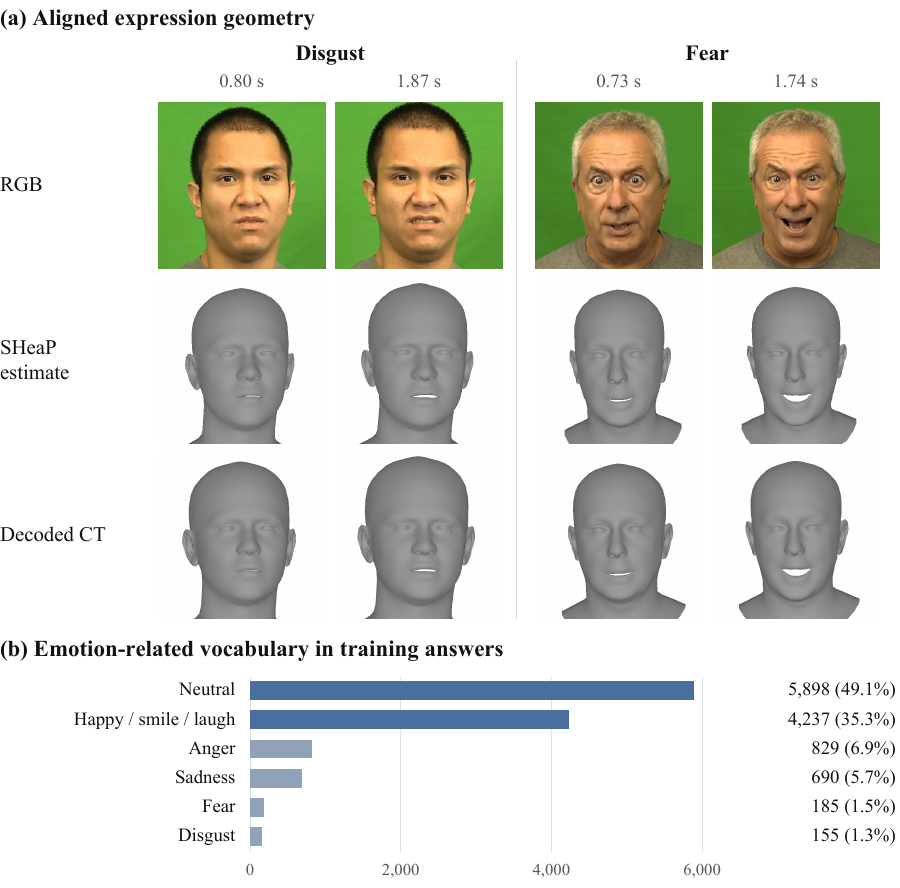}
\caption{Expression geometry and training-answer coverage. (a) Corresponding RGB, SHeaP-estimated, and CT-decoded geometry at two times in each of two CREMA-D clips; headings denote clip-level emotion labels. Both geometry rows retain the same per-clip identity shape, averaged over the first 16 valid frames, along with their respective pose, translation, and camera projection. All rows use the same source-image crop. CT uses the middle tokenizer operating point in Table~\ref{tab:understanding_transfer}. (b) Counts and percentages of 12,015 training answers containing each recorded emotion-related word family. Counts overlap and include negated mentions; they characterize answer vocabulary rather than emotion-class frequencies.}
\label{fig:cremad_expression_evidence}
\end{figure}

\begingroup
On the same 337 CREMA-D examples, the matched-SFT sparse-RGB control obtains 37.98\% accuracy and 35.44\% macro-F1.

Figure~\ref{fig:cremad_expression_evidence} provides complementary evidence for this transfer gap. In the illustrated CREMA-D clips, mouth opening is visible in both geometry rows, while some brow, nose, and upper-lip cues are weaker than in RGB, including in the source SHeaP estimates. The training answers also exhibit an uneven affective vocabulary: neutral and happy/smile/laugh terms occur in 49.1\% and 35.3\% of the 12,015 answers, compared with 1.5\% for fear and 1.3\% for disgust. These observations motivate improving fine-grained expression preservation and diversifying emotion-related supervision for cross-scenario transfer.
\endgroup

\subsubsection{Joint Qualitative Comparison}
\label{app:joint_qualitative}
Figure~\ref{fig:qualitative_reconstruction} uses corresponding two-second clips. Sparse and dense RGB consume 4 and 50 VVenC-reconstructed frames, respectively, with 288 and 3,600 visual tokens; Proposed uses 50 conferencing tokens. Rates are measured over the corresponding person's full 500-frame sequence under Section~\ref{sec:temporal_tokenizer}. Renderer checkpoints follow Appendix~\ref{app:checkpoint_selection}.

\subsubsection{Geometric Sensitivity Analysis Protocol}
\label{app:geometric_grounding}
\paragraph{Inputs and score.}
Figure~\ref{fig:geometric_grounding} illustrates local answer sensitivity for one person under selected jaw-opening trajectories. The 6~kbps-target SFT model receives 108 decoded latent coordinates and 12 physical coordinates without standardization. Each sequence contains 50 frames at 25~fps. Only the jaw $x$ axis-angle control varies through an initial hold, smooth opening, and final hold; other inputs, shape, decoder, camera, and renderer remain fixed. Opening amplitudes follow the sweep shown in the figure. The question is \emph{From the beginning to the end of this clip, does the mouth become more open? Answer only Yes or No.} The score is the raw first-answer-token Yes-minus-No logit.

\paragraph{Gradient visualization.}
We project the input gradient onto latent/jaw coordinates and push it through the geometry decoder as in Equation~\ref{eq:geometric_sensitivity}. The visualization uses one shared gradient normalization and a shared displacement-magnitude scale set at the 99th percentile over the original full visualization collection. These fixed scales are applied to the selected displayed frames, with consistent arrow enlargement and anchor subsampling.

\subsection{Alternative Adaptation Objectives}
\label{app:adaptation_objectives}
We additionally examine response-level and intermediate-feature distillation as exploratory alternatives for language adaptation, motivated by prior multimodal distillation work~\citep{fang2021distill,xu2024llavadi,feng2025emkd}. The objectives and controlled comparisons are detailed below.

\subsubsection{Objective Definitions}
Each enabled loss has weight one. KD is teacher-to-student forward KL at temperature 2, scaled by $2^2$, using the top 512 teacher entries plus a tail bucket. Hidden uses block-34 outputs before final RMSNorm at valid prefill text positions. With $\Delta_s=h_s^{\mathrm{normal}}-h_s^{\mathrm{hardoff}}$ and $\Delta_t=h_t^{\mathrm{normal}}-h_t^{\mathrm{hardoff}}$,
\begin{equation}
\mathcal{L}_{\mathrm{Hidden}}=
\operatorname{mean}\left[\left(\frac{\Delta_s-\Delta_t}{\max(\mathrm{RMS}_t,10^{-6})}\right)^2\right],
\end{equation}
where $\mathrm{RMS}_t$ is the elementwise RMS of the cached teacher residual. Hardoff preserves token positions while blocking nonvisual queries from visual keys/values. Both student branches receive gradients, the teacher is frozen, and no hidden-loss warmup is used.

\begin{table}[htb]
\centering
\caption{Exploratory language-adaptation objectives on two fixed test subsets with the earlier face-crop $6$~kbps-target codec and three adaptation epochs. Each entry reports correct answers / test size and accuracy. Hidden denotes layer-34 residual supervision under the normal-hardoff configuration; each row is a single training run.}
\label{tab:adaptation_objectives}
\begin{tabular}{@{}lcc@{}}
\toprule
Objective & STATE: correct / 589 (\%) & CREMA-D: correct / 337 (\%) \\
\midrule
SFT & 341 / 589 (57.89) & 70 / 337 (20.77) \\
SFT+KD & 335 / 589 (56.88) & 71 / 337 (21.07) \\
Hidden-only & 329 / 589 (55.86) & 69 / 337 (20.47) \\
SFT+Hidden & 341 / 589 (57.89) & 72 / 337 (21.36) \\
SFT+KD+Hidden & 337 / 589 (57.22) & 69 / 337 (20.47) \\
KD+Hidden & 334 / 589 (56.71) & 73 / 337 (21.66) \\
\bottomrule
\end{tabular}
\end{table}

\subsubsection{Exploratory Objective Comparison}
\label{sec:language_adaptation_evaluation}
Table~\ref{tab:adaptation_objectives} uses the earlier epoch-3, 6~kbps-target codec and original teacher answers, whereas the main SFT results use 15-epoch codecs and 960 agent-replaced answers. Within this comparison, all six runs share data/codec version, seed, effective batch size 16, three epochs, and learning rates; physical batch sizes and forward implementations differ.

KD and hidden supervision add no consistent benefit here; the main experiments use SFT.

\end{document}